\documentclass[aps,pre,reprint,letterpaper,superscriptaddress]{revtex4-2}

\usepackage{amsmath,amssymb}
\usepackage{stmaryrd}

\usepackage[colorlinks = true,
            linkcolor = black!50!red,
            urlcolor  = black!50!red,
            citecolor =  black!50!red,
            anchorcolor = black!50!red]{hyperref}

\usepackage[table]{xcolor}
\usepackage{amsmath,accents}


\usepackage{dsfont}

\usepackage{mdframed}

\usepackage[T1]{fontenc}
\usepackage[utf8]{inputenc}
\usepackage[english]{babel}
\usepackage{csquotes} 

\DeclareUnicodeCharacter{0229}{\c{e}}

\usepackage{capt-of} 

\usepackage{pgfplots}
\usepackage{pgfplotstable}

\pgfplotsset{compat=1.18}

\newcommand{\refvalSansSource}{3602051.5742}
\newcommand{\refvalSource}{24613486.338}

\begin{document}

\title{Cumulative Monte Carlo estimators for Robin boundary conditions\\ in the weak-absorption regime
}

\author{d'Alençon Louis}
\thanks{These authors contributed equally as first authors.}
\affiliation{LMD/IPSL, Sorbonne Université, CNRS, École Polytechnique, ENS, Paris, France.}
\author{Yaacoub Daniel}
\thanks{These authors contributed equally as first authors.}
\affiliation{LAPLACE, Université de Toulouse, CNRS, INPT, UPS, Toulouse, France.}

\author{Bati Megane}
\affiliation{IRIT, Université de Toulouse, CNRS, UPS, Toulouse, France.}
\affiliation{LAPLACE, Université de Toulouse, CNRS, INPT, UPS, Toulouse, France.}
\author{Blanco Stéphane}
\affiliation{LAPLACE, Université de Toulouse, CNRS, INPT, UPS, Toulouse, France.}
\author{Boiteau Mathis}
\affiliation{LAPLACE, Université de Toulouse, CNRS, INPT, UPS, Toulouse, France.}
\author{Dauchet Jeremi}
\affiliation{Université Clermont Auvergne, Clermont Auvergne INP, CNRS, Institut Pascal, F-63000 Clermont-Ferrand, France.}
\author{Dutour Sebastien}
\affiliation{LAPLACE, Université de Toulouse, CNRS, INPT, UPS, Toulouse, France.}
\author{Fournier Richard}
\affiliation{LAPLACE, Université de Toulouse, CNRS, INPT, UPS, Toulouse, France.}
\author{Hourdin Frédéric}
\affiliation{LMD/IPSL, Sorbonne Université, CNRS, École Polytechnique, ENS, Paris, France.}
\author{Loehrmann, Antoine}
\affiliation{Airbus, Toulouse}
\author{Villefranque Najda}
\affiliation{Centre National de Recherches Météorologiques, UMR 3589 CNRS, Météo France, Toulouse, France.}
\affiliation{LAPLACE, Université de Toulouse, CNRS, INPT, UPS, Toulouse, France.}
\author{Vourc'h Thomas}
\affiliation{Université Clermont Auvergne, Clermont Auvergne INP, CNRS, Institut Pascal, F-63000 Clermont-Ferrand, France.}



\date{\today}

\begin{abstract}
Diffusion problems with Robin boundary conditions admit two equivalent Feynman--Kac formulations: a stopping-time representation based on a killed reflected Brownian motion and a multiplicative representation based on a boundary-local-time survival functional. 
Although equivalent at the level of the physical observable, these formulations lead to different Monte Carlo strategies, particularly in the regime of weak boundary absorption, where explicit sampling of the termination event can become computationally costly.
In this work, two cumulative Monte Carlo estimators are developed from the multiplicative formulation, exploiting the successive contributions carried by the boundary-interaction history. 
Their construction relies on a probabilistic-jump representation of the semi-reflected Brownian motion. 
We establish that their relative variance decreases linearly with the boundary absorption probability. 
Furthermore, the truncation error associated with the underlying infinite-series representation can be controlled with a logarithmic complexity. 
As a result, for a prescribed statistical accuracy, the computational cost of the method remains uniformly bounded, in contrast with standard estimators whose cost diverges in the weak absorption probability limit.
These results highlight the computational advantages of cumulative estimators based on the multiplicative formulation and establish their efficiency in treating diffusion problems with Robin boundary conditions.
\end{abstract}

\maketitle

\section{Introduction}

The Feynman--Kac representations today stand among the most powerful conceptual frameworks for bridging deterministic physical equations with their probabilistic counterparts \cite{Bachelier_1901,Einstein_1905,Smoluchowski_1906,Wiener_1921,Kakutani_1944,Feynman_1948,Kac_1951}. They establish a direct correspondence between classical analytical formulations and the stochastic dynamics of elementary trajectories, allowing the solution of a partial differential equation to be interpreted as an expectation over a space of paths \cite{Onsager_1953,Tessendorf_1987,tregan2023coupling}. 
This dual determinisitic-probabilistic interpretation, based on linearity, has disseminated in most fields of linear physics as for instance diffusive phenomena including heat transfers \cite{Lewy_1928,Haji_1966,Elepov_1969,tregan2023coupling}, wave propagation \cite{Kac_1974,Budaev_2005,Dauchet_2023}, or
linear transport including neutronics and radiative transfer \cite{Maire_2006,Lejay_2010,Tessendorf_1987}.
In this view, Monte Carlo estimators arise as the natural algorithmic translation of this formalism, transforming the functional representation of a physical quantity into a statistically driven sampling process suitable for numerical computation.\\

This perspective has been gaining considerable momentum, driven by the convergence of simulation needs across the physical, computational, and computer sciences \cite{ibarrart2018combined,villefranque2022teapot,bati2023coupling,penazzi2024path,caliot2024coupled,tregan2023coupling,sans2022solving,sawhney2023walk,miller2024walkin,dauchet2023wave,villefranque2019path,dauchet2018addressing,terree2022addressing,tregan2019transient,nyffenegger2023monte,nyffenegger2024spectrally,Ibarrart_2025}. In computational physics, continuum mechanics, heat transfer, solid-state physics, and electromagnetism, probabilistic formulations have become essential tools for handling complex geometries, heterogeneous materials, and intricate boundary or coupling conditions that govern energy or flux exchanges across interfaces. Similarly, they have been widely adopted within computer graphics and visual computing, where solving Poisson or diffusion-type equations under finely constrained geometries has become a standard procedure, for instance in surface smoothing, denoising, field decomposition, or diffuse light simulation.
Across all these fields, the Feynman–Kac framework provides a unified and expressive language to describe, in terms of expectations, the mechanisms of transport, reflection, attenuation, and interfacial coupling \cite{tregan2023coupling,Sabelfeld_2016,Sabelfeld_2017}.\\

From a theoretical standpoint, recent developments in applied probability have significantly refined the analysis of Monte Carlo estimators derived from Feynman–Kac representations.
Much of this work has concentrated on constructing unbiased schemes and on establishing precise results concerning the propagation of variance in stochastic formulations of elliptic and parabolic problems.
The contributions of Simonov and collaborators offer a representative example: for elliptic equations with mixed boundary conditions, they have shown how to define statistically exact estimators while preserving the full mathematical consistency of the underlying diffusion process \cite{Ermakov_1989}.
More broadly, these advances have clarified the status of probabilistic representations as rigorous analytical tools, complementary to deterministic formulations rather than merely alternative to them.
They reaffirm the Feynman--Kac framework as a unifying structure that connects the analytical treatment of boundary value problems with the stochastic dynamics of the associated diffusion processes.\\

Among the boundary conditions encountered in diffusion problems, Robin-type conditions raise particularly interesting questions for probabilistic modelling. 
They describe partial exchange between a domain and its surroundings and arise, for instance, in heat transfer problems involving convective boundary conditions. 
Unlike purely absorbing or reflecting boundaries, they combine both mechanisms: a particle reaching the boundary may be absorbed, but may also continue its motion within the domain. 
In the probabilistic description, this partial absorption is governed by the accumulated boundary local time of the reflected diffusion process \cite{Papanicolaou_1990,Zhou_2016,Skorokhod_1961,Levy_1965,Grebenkov_2019,Zhou_2017,Ye_2025,Brosamler_1976,Hsu_1985,Bencherif_2009}. The resulting repeated interactions with the boundary introduce specific challenges for the construction and statistical efficiency of Monte Carlo estimators.
These challenges become particularly pronounced in the regime of weak boundary absorption, corresponding to small boundary exchange coefficients. 
In this limit, trajectories may undergo numerous successive reflections before absorption occurs, resulting in long-lived paths and an increasing number of boundary interactions. 
 Consequently, Monte Carlo estimators relying on the explicit sampling of the termination event can become increasingly costly. 
 Maintaining a prescribed statistical accuracy may then require substantial computational effort, even though the underlying diffusion problem remains unchanged. 
 This raises a natural question: 
 can the probabilistic representation of the same physical process be exploited differently to retain the information carried by successive boundary interactions without relying exclusively on the explicit sampling of the termination event?\\

The Feynman--Kac representation of Robin boundary conditions offers two equivalent ways of describing the underlying partially reflected diffusion process: 
the \emph{stopping-time formulation}, based on a killed process, and the \emph{multiplicative formulation}, based on a survival functional. 
Both rely on the same reflected Brownian motion and account for boundary absorption through its accumulated local time. 
 In the former, absorption is represented by a random termination time, whereas in the latter, it is incorporated through a multiplicative weighting of the trajectory. 
 These two formulations are probabilistically equivalent: the multiplicative survival functional corresponds precisely to the conditional probability that the killed process has not yet been absorbed. 
 Their equivalence at the level of the probabilistic representation, however, does not imply equivalent computational performances. 
 In particular, they provide distinct starting points for constructing Monte Carlo estimators, opening the way to alternative strategies for exploiting the history of boundary interactions.\\

The present work investigates these strategies by constructing and analysing Monte Carlo estimators derived from both formulations. 
The canonical stopping-time formulation leads to \(W_1\), a standard estimator based on the explicit simulation of the killing event. 
The multiplicative formulation, in contrast, exhibits a new estimator \(W_2\), expressed as the sum of to two cumulative estimators, denoted \(W_{2,h}\) and \(W_{2,s}\), which exploit the successive contributions carried by the boundary-interaction history through multiplicative weighting. 
Their construction relies on a representation of the semi-reflected Brownian motion in terms of probabilistic jumps, providing a convenient means of handling successive boundary interactions within the sampling procedure. 
The focus of the present work is to establish the statistical properties and computational advantages that can be obtained by exploiting the multiplicative formulation cumulatively. 
We show that the relative variance of the cumulative estimators \(W_{2,h}\) and \(W_{2,s}\) decreases linearly with the boundary absorption probability in the weak-absorption regime. 
Furthermore, the truncation error associated with the infinite-series representation underlying the multiplicative construction can be controlled with a truncation depth that grows only logarithmically with the prescribed accuracy. 
 These properties have direct consequences for computational efficiency: for a prescribed statistical accuracy, the computational cost of the \(W_2\) formulation remains uniformly bounded as the boundary absorption probability vanishes, in contrast with the diverging cost of standard stopping-time estimators. 
 These results demonstrate the potential of cumulative estimators based on the multiplicative Feynman--Kac formulation for the efficient numerical treatment of diffusion problems with Robin boundary conditions.\\

The paper is organized as follows. 
Section~\ref{sec:2} introduces the diffusive model and recalls its standard integral and probabilistic representations. 
 Section~\ref{sec:3} presents the representation of the semi-reflected Brownian motion in terms of probabilistic jumps and introduces the associated Monte Carlo estimators. 
 The stopping-time formulation and its corresponding killed-process estimator \(W_1\) are first considered, followed by the multiplicative formulation and the cumulative estimators \(W_{2,h}\) and \(W_{2,s}\). 
 Section~\ref{sec:4} establishes the statistical properties of the latter estimators, with particular attention to their behaviour in the weak-absorption regime. 
 Finally, Section~\ref{sec:5} analyses the computational cost of \(W_2\) for a prescribed statistical accuracy.

\section{Diffusive model and standard probabilistic representations}\label{sec:2}

A stationary diffusion process with a volumetric source is considered,
in which the diffusion coefficient \(D(\mathbf{x})>0\) may vary spatially within the domain~\(\Omega\).
This model, which serves as the basis for the estimators developed in the following sections,
represents the canonical form of divergence-type elliptic problems
subject to Robin boundary conditions.
The governing equation reads:
\begin{equation}
\boldsymbol{\nabla}\!\cdot\!\big(D(\mathbf{x})\,\boldsymbol{\nabla} u(\mathbf{x})\big) + s(\mathbf{x}) = 0, 
\qquad \forall\, \mathbf{x} \in \Omega,
\label{eq:diffusion}
\end{equation}
where \(u(\mathbf{x})\) denotes the diffused quantity
and \(s(\mathbf{x})\) the volumetric source term.

\vspace{1em}

\noindent
On the boundary of the domain, denoted $\partial\Omega$, a Robin-type condition is prescribed,
involving the exchange coefficient \(\alpha(\mathbf{y})\) and the imposed external value \(u_{\text{ext}}(\mathbf{y})\):
\begin{equation}
-\,D(\mathbf{y})\,\boldsymbol{\nabla} u(\mathbf{y})\!\cdot\!\mathbf{n}(\mathbf{y})
= \alpha(\mathbf{y})\,\big[u(\mathbf{y}) - u_{\text{ext}}(\mathbf{y})\big],
\qquad \forall\, \mathbf{y} \in \partial\Omega,
\label{eq:robin}
\end{equation}
where \(\mathbf{n}(\mathbf{y})\) denotes the unit outward normal to~\(\Omega\) at the boundary point~\(\mathbf{y}\).

At this stage, it is useful to recall the two fundamental representations
that form the foundation of statistical estimators
and, consequently, of the Monte Carlo methods discussed above.
The first is the analytical representation in terms of a propagator,
inherited from Green-type formulations,
in which the solution is interpreted as the response of the system to a localized source \cite{Green_1828}.
The second relies on the probabilistic formulation given by the Feynman–Kac relation,
which explicitly introduces the path space associated with
the stochastic process governing the system dynamics \cite{Wiener_1921,Kac_1951,Feynman_1948,Kakutani_1944,Ito_1944}.
These two viewpoints, one based on analytical treatment through propagators
and the other on the probabilistic description of paths,
constitute complementary conceptual frameworks
that guide the formulation, analysis, and numerical implementation
of statistical simulation methods of the Monte Carlo type.

The essential elements of these two representations are summarized in Box~\ref{fig:green-fk-robin}.
Without entering at this stage into the formal details or the theoretical and numerical challenges
that arise when constructing a statistical estimator suitable for Monte Carlo simulation,
it is nevertheless instructive to pause and examine
how these two perspectives connect and complement each other.

\begin{itemize}
\item The Feynman–Kac formalism translates diffusion equations into a stochastic language, expressing the field as an expectation over random paths and making explicit 
the connection between analytic structure and particle-like dynamics.
This viewpoint naturally connects with the kinetic description of particles,
as inherited from Boltzmann-type formulations,
where the dynamics are likewise interpreted through the statistics of individual trajectories.
In this sense, the stochastic path formulation is not merely an abstract construction:
it extends and unifies, within a consistent probabilistic language,
the older tradition of kinetic and particle transport models.

Considering the killed-process formulation presented in Box~\ref{fig:green-fk-robin},
that is, a representation in which paths terminate on the boundary condition $u_{\text{ext}}$
(\textit{e.g} the surrounding fluid temperature in heat transfer problems),
the expected value can be expressed as a functional integral over the path space~$\mathcal{R}_\Gamma$:
\begin{equation}
\label{eq:chem_complet}
\hspace{0.6cm}u(\mathbf{x})=\hspace{-0.1cm}
\int_{\mathcal{R}_\Gamma} \hspace{-0.2cm}
p_\Gamma(\gamma)\,\mathcal{D}\gamma
\left[
u_{\text{ext}}\!\big(\boldsymbol{\gamma}(\tau(\gamma))\big) 
+ 
\int_0^{\tau(\gamma)} \hspace{-0.4cm}s\big(\boldsymbol{\gamma}(\xi)\big)\,\mathrm{d}\xi
\right].
\end{equation}
Here, $\gamma \in \mathcal{R}_\Gamma$ denotes a path ($\boldsymbol{\gamma}$ denotes the function $\xi \mapsto \boldsymbol{\gamma}(\xi)$ taking values in $\mathbb{R}^d$),
$p_\Gamma(\gamma)$ represents the associated probability density in a heuristic sense, $\tau(\gamma)$ is the stopping time corresponding to absorption at the boundary,
and $\mathcal{D}\mathds{P}[\gamma]=p_\Gamma(\gamma)\mathcal{D}\gamma$ denotes the path measure (the Wiener measure) on~$\mathcal{R}_\Gamma$ \cite{Wiener_1921,Onsager_1953}.
The path space~$\mathcal{R}_\Gamma$ thus represents the set of all trajectories
that start at~$\mathbf{x}$ and terminate upon absorption at the boundary~$\partial\Omega$.
This does not correspond to the first hitting point of the process on the boundary,
but rather to the effective point of absorption, since the path may interact repeatedly
with the wall before being finally absorbed.
This distinction follows directly from the definition of the reflected process
associated with Robin boundary conditions,
in which each interaction with the boundary is governed by
a probabilistic mechanism of reflection or absorption.

\begin{figure*}[t]
\centering
\begin{minipage}{1\textwidth}
\begin{mdframed}[linewidth=0.7pt,backgroundcolor=gray!2,roundcorner=5pt]
\small
\textbf{Box 1 — Integral and probabilistic representations of the solution.}\\[0.4em]
\noindent
The solution of the stationary, non-homogeneous diffusion problem
\eqref{eq:diffusion}–\eqref{eq:robin} can be expressed in two classical
and equivalent ways: the \emph{Green integral formulation} and the
\emph{Feynman–Kac probabilistic formulation} \cite{Papanicolaou_1990,Zhou_2016}.

\vspace{0.5em}
\noindent
\textbf{(a) Green’s integral formulation.}
The Green function \(G(\mathbf{x},\mathbf{y})\) is introduced, satisfying
\begin{equation}
\mathcal{L}_{\mathbf{y}} G + \delta(\mathbf{x}-\mathbf{y}) = 0
\quad \text{in } \Omega,
\qquad
-\,D(\mathbf{y})\,\partial_{n_{\mathbf{y}}} G
= \alpha(\mathbf{y})\,G \quad \text{on } \partial\Omega,
\end{equation}
where \(\mathcal{L}[v] = \boldsymbol{\nabla}\!\cdot(D\boldsymbol{\nabla} v)\) and $\delta$ is the Dirac function.
The solution then reads
\begin{equation}
u(\mathbf{x})
= \int_{\Omega} G(\mathbf{x},\mathbf{y})\,s(\mathbf{y})\,\mathrm{d}\mathbf{y}
+ \int_{\partial\Omega} \alpha(\mathbf{y})\,G(\mathbf{x},\mathbf{y})\,u_{\text{ext}}(\mathbf{y})\,\mathrm{d}\Gamma(\mathbf{y}).
\end{equation}

\vspace{0.6em}
\noindent
\textbf{(b) Feynman–Kac probabilistic formulation.}
To the elliptic operator
\(\mathcal{L}[v] = \boldsymbol{\nabla}\!\cdot\!\big(D(\mathbf{x})\,\boldsymbol{\nabla} v\big)\)
a reflected diffusion process is associated
\(\{\mathbf{X}_t\}_{t\ge0}\) governed by the stochastic dynamics \cite{Skorokhod_1961,Levy_1965}.
\begin{equation}
\mathrm{d}\boldsymbol{\mathcal{X}}_t
= \boldsymbol{\nabla}D(\boldsymbol{\mathcal{X}}_t)\text{d}t+\sqrt{2\,D(\boldsymbol{\mathcal{X}}_t)}\,\mathrm{d}\boldsymbol{\mathfrak{W}}_t
-\mathbf{n}(\boldsymbol{\mathcal{X}}_t)\,\mathrm{d}L_t~~~~~~~~;~~~~~~~~\boldsymbol{\mathcal{X}}_0=\mathbf{x},
\end{equation}
where \(\boldsymbol{\mathfrak{W}}_t\) is a standard Brownian motion (Wiener process) in \(\mathbb{R}^d\),
and \(\mathbf{n}(\boldsymbol{\mathcal{X}}_t)\) denotes the outward unit normal to \(\partial\Omega\)
at the point of contact.
The process \(\boldsymbol{\mathcal{X}}_t\) remains within \(\overline{\Omega}\),
and the \emph{local time} \(L_t\) is an increasing measure such that
\begin{equation}
L_0 = 0, \qquad
L_t \text{ increases only when } \boldsymbol{\mathcal{X}}_t \in \partial\Omega,
\end{equation}
quantifying the cumulative amount of contact of \(\boldsymbol{\mathcal{X}}_t\) with the boundary.
In dimension \(d\), it can be defined as
\begin{equation}
L_t
= \lim_{\varepsilon\to 0}
\frac{2D(\boldsymbol{\mathcal{X}}_t)}{\varepsilon}
\int_0^t \mathds{1}_{\{\boldsymbol{\mathcal{X}}_t\in\Omega_\varepsilon\}}\,\mathrm{d}s,
\end{equation}
with the $\varepsilon$-shell $\Omega_\varepsilon:=\{\mathbf{x}\in\mathring{\Omega}:|\mathbf{x}-\mathbf{y}|<\varepsilon~\forall\mathbf{y}\in\partial\Omega\}$ and \([L_t] =[L]\), so that \(\mathrm{d}L_t\) has the dimension of a displacement.

\vspace{0.5em}
\noindent
Setting \(\beta(\mathbf{x}) = \alpha(\mathbf{x}) / D(\mathbf{x})\),
two equivalent representations follow (See \ref{app:A}).

\smallskip
\textit{(i) Multiplicative form (survival functional).}\\[-0.2em]
\begin{equation}
M_t = \exp\!\Big(-\!\int_0^t \beta(\boldsymbol{\mathcal{X}}_s)\,\mathrm{d}L_s\Big),
\quad
u(\mathbf{x}) = \mathds{E}\!\left[
\int_0^{+\infty}\! M_t\,s(\boldsymbol{\mathcal{X}}_t)\,\mathrm{d}t
+ \!\int_0^{+\infty}\! M_t\,\beta(\boldsymbol{\mathcal{X}}_t)\,u_{\text{ext}}(\boldsymbol{\mathcal{X}}_t)\,\mathrm{d}L_t
\right].\label{eq:multiplicative}
\end{equation}

\smallskip
\textit{(ii) Stopping-time form (killed process).}\\[-0.2em]
\begin{equation}
\mathcal{T}_s = \inf\!\left\{t>0 : \int_0^t \beta(\boldsymbol{\mathcal{X}}_s)\,\mathrm{d}L_s > \mathcal{E}\right\},
\quad \mathcal{E} \sim \mathrm{Exp}(1),\label{eq:stopping_time}
\end{equation}
and
\begin{equation}
u(\mathbf{x})
= \mathds{E}\!\left[
\int_0^{\mathcal{T}_s}\! s(\boldsymbol{\mathcal{X}}_t)\,\mathrm{d}t
+ u_{\text{ext}}(\boldsymbol{\mathcal{X}}_{\mathcal{T}_s})
\right].\label{eq:killed}
\end{equation}
The two formulations are related through
\begin{equation}
\mathds{E}\!\left[\int_0^{\mathcal{T}_s}\! F_t\,\mathrm{d}t\right]
= \mathds{E}\!\left[\int_0^{+\infty}\!
e^{-\int_0^t \beta(\boldsymbol{\mathcal{X}}_s)\,\mathrm{d}L_s}\,F_t\,\mathrm{d}t\right].\label{eq:functional_relation}
\end{equation}

\vspace{0.6em}
\noindent
Hence, \(D\) controls both diffusion within the domain
and the normal displacement intensity during reflection,
while \(\alpha\) governs the probability of absorption at the boundary
through the exponential factor \(\exp(-\!\int (\alpha/D)\,\mathrm{d}L_t)\).
These two representations correspond to equivalent formulations of the
\emph{partially reflected Brownian motion} (PRBM)~\cite{Skorokhod_1961,Levy_1965,lions1984,Papanicolaou_1990,Grebenkov_2019,Zhou_2017}.
\end{mdframed}
\caption{Equivalent Green and Feynman–Kac representations of the stationary diffusion problem with Robin boundary condition.}
\label{fig:green-fk-robin}
\end{minipage}
\end{figure*}

To make the probabilistic structure of the previous representation explicit,
an expectation over the volumetric contribution of the source term is introduced:
\begin{equation}
\label{eq:chem_complet_probab}
\hspace{0.55cm}u(\mathbf{x})= \hspace{-0.15cm}
\int_{\mathcal{R}_\Gamma} \hspace{-0.2cm}
p_\Gamma(\gamma)\,\mathcal{D}\gamma
\left[
u_{\text{ext}}\!\big(\boldsymbol{\gamma}(\tau(\gamma))\big) 
+ \hspace{-0.15cm}
\int_0^{\tau(\gamma)} \hspace{-0.35cm}
p_\Xi(\xi)\,
\frac{s(\boldsymbol{\gamma}(\xi))}{p_\Xi(\xi)}\,\mathrm{d}\xi
\right],
\end{equation}
where $p_\Xi$ denotes an arbitrary probability density defined over the considered interval,
and $\Xi$ is the corresponding random variable.

\vspace{0.5em}
\noindent
This expression highlights the underlying probabilistic structure
and naturally leads to a Monte Carlo sampling scheme.
The procedure can be described as follows:
a path $\gamma$ is first generated according to the law of the reflected Brownian process,
together with its stopping time $\tau(\gamma)$.
The quantity inside the brackets is then evaluated:
the first term corresponds to the boundary value $u_{\text{ext}}$
at the point of absorption,
while the second represents the contribution of the volumetric source,
obtained by sampling the random variable~$\Xi$
from the density $p_\Xi$ and computing the factor $\tfrac{s(\boldsymbol{\gamma}(\Xi))}{p_\Xi(\Xi)}$.
In the particular case where the source $s$ is piecewise constant,
this integration can be performed more directly
by multiplying the value of the source by the residence time of the path
within the corresponding subdomain.

\item
The propagator representation (or Green’s integral formulation, presented in Box~\ref{fig:green-fk-robin})
naturally complements the probabilistic Feynman–Kac viewpoint,
whose main practical difficulty lies in the ability to sample realizations
of the reflected Brownian motion.
By construction, a Brownian path is continuous but nowhere differentiable,
and its entire trajectory cannot be generated explicitly,
in contrast with Boltzmann-type random walks, whose steps can be constructed sequentially.
It is precisely at this stage that the propagative approach becomes relevant,
offering an equivalent reformulation of the problem based on the local properties
of the propagator rather than on the direct simulation of the stochastic path.

The idea is the same as the one underlying Walk-on-Spheres algorithms for Dirichlet problems~\cite{Muller_1956} :  rewrite the integral representation
not on the physical boundary~$\partial\Omega$,
where the propagator rarely admits a usable analytical expression,
but on an auxiliary surface~$\mathcal{S}$, typically a sphere centered at~$\mathbf{x}$ and inscribed within~$\Omega$.
The propagator associated with this surface is known analytically for homogeneous $D$,
allowing for a local evaluation of the solution by averaging.
However, the values of~$u$ on~$\mathcal{S}$ are not known \emph{a priori},
since $\mathcal{S}$ does not coincide with the physical boundary.
Here enters the principle of \emph{double randomization}:
whenever a quantity acting as a weight in a Monte Carlo estimator
can itself be expressed as an expectation,
the simulation may be recursively extended by drawing a single realization of this new expectation,
thus propagating the sampling process.

When the path eventually reaches the physical boundary~$\partial\Omega$,
a specific treatment is required to account for the Robin condition,
which combines reflection and absorption effects.
This treatment naturally fits within boundary integral formulations
based on Green’s second identity,
where the boundary contribution is expressed through a coupling term
between the solution and its normal flux.

The resulting sampling procedure therefore does not aim to reconstruct
the entire Brownian trajectory,
but rather to generate a sequence of points whose distribution reproduces,
in law, the successive positions of the reflected process.
This approach preserves the statistical consistency of the underlying stochastic model
while avoiding explicit simulation of the continuous path.
It remains formally exact within the interior of the domain,
although special care is required
when the process approaches the physical boundary~$\partial\Omega$,
where the effects associated with the Robin condition become significant.
\end{itemize}

\section{Representation of the Semi-Reflected Brownian Motion in Terms of Probabilistic Jumps}\label{sec:3}

In the previous section, and particularly in Box~\ref{fig:green-fk-robin},
the theoretical foundations of the reflected Brownian process
associated with Robin-type boundary conditions were recalled.
Without revisiting in detail the boundary treatment mechanisms which enforce flux continuity at the interface (and incorporate partial absorption effects) it becomes clear that constructing a Monte Carlo algorithm
to evaluate any observable derived from the field~$u$
amounts to generating Brownian trajectories
that are consistent with this boundary physics.

In practice, the main difficulty lies precisely in the boundary condition:
exact formulations leading to unbiased estimators
are often intricate and numerically cumbersome.
For this reason, most operational approaches
recast the boundary reflection into a \emph{probabilistic jump representation},
providing a controlled and often remarkably accurate approximation.
Box~\ref{fig:coherence-paroi-delta} illustrates, in terms of approximation level
and physical consistency, how the Robin condition
can be interpreted and implemented through such probabilistic jumps at the boundary.

In what follows, for the sake of clarity, the discussion is restricted to the case where the Brownian particle,
when re-injected into the domain, is placed at a normal distance~\(\delta\) from the boundary.
This simplification does not affect the generality of the subsequent results.
Using the notation introduced in Box~\ref{fig:coherence-paroi-delta},
the following local relation is then obtained for $\mathbf{y} \in \partial\Omega$:
\begin{equation}
u(\mathbf{y})
=\,[1-p(\mathbf{y})]\,u(\mathbf{y}-\delta\,\mathbf{n})
\;+\;
p(\mathbf{y})\,u_{\mathrm{ext}}(\mathbf{y})
\end{equation}
where $p(\mathbf{y})$ is the absorption probability at position $\mathbf{y}$.
Consequently, it is natural to express the solution~$u(\mathbf{x})$
in a recursive form, defined over successive path spaces
associated with the first returns to the boundary:

\begin{multline}
u(\mathbf{x})=
\int_{D_\Gamma} p_\Gamma(\gamma)\, \mathcal D\gamma
\Big[
p(\mathbf{y})\,u_{\text{ext}}(\mathbf{y})
+ \big(1-p(\mathbf{y})\big)\,
u(\mathbf{y}-\delta \mathbf{n})
\\
+ \int_0^{\tau(\gamma)} p_\Xi(\xi)\, d\xi\,
\frac{s(\mathbf{\gamma}(\xi))}{p_\Xi(\xi)}
\Big].
\label{eq:u_robin}
\end{multline}

where the following notations are used:
\begin{equation}
\mathbf{y}\equiv \boldsymbol{\gamma}\big(\tau(\gamma)\big),~~~~
\delta \mathbf{n}\equiv \delta\big(\mathbf{y}\big)\,\mathbf{n}\big(\mathbf{y}\big).
\end{equation}

Here, for any point~$\mathbf{x}$ located inside the domain,
that is, in the set~$\mathring{\Omega}\equiv \Omega \setminus \partial \Omega$,
the symbol~$D_\Gamma$ denotes the space of Brownian paths
originating from~$\mathbf{x}$ and terminating at the first encounter
with the boundary~$\partial \Omega$, and not necessarily at absorption as was the case in \eqref{eq:chem_complet}.
The corresponding exit time associated with a given path~$\gamma$
is denoted by~$\tau(\gamma)$.

In order to keep this notation consistent even when the starting point lies on the boundary
(\(\mathbf{x} \in \partial \Omega\)),
the following convention is adopted:
in this case, $D_\Gamma$ denotes the space of paths constructed by starting from~$\mathbf{x}$,
performing an initial discrete jump of length~$\delta(\mathbf{x})$ along the inward normal direction,
and then evolving as a Brownian process
until the first encounter with the boundary.
The main advantage of this convention is that it simplifies
the reading of the subsequent equations.
It also makes clear that the approximation introduced at the boundary
appears only through the definition of the path space originating from the boundary,
without altering the overall structure of the integral expressions.


\clearpage

\onecolumngrid
\begingroup
\centering
\refstepcounter{figure}
\begin{minipage}{1\textwidth}
\begin{mdframed}[linewidth=0.7pt,backgroundcolor=gray!2,roundcorner=5pt]
\small
\noindent
\textbf{Box 2 — Finite-jump wall rule and consistency of viewpoints.}\\[0.4em]

The behavior of a reflected Brownian motion subject to a Robin-type boundary condition
is approximated near~$\partial\Omega$
by means of a simple microscopic rule:
at each impact point~$\mathbf{y}\in\partial\Omega$, the path is 
\emph{either} absorbed (i.e., injected into the exterior)
with probability
\begin{equation}
p \;=\; \frac{\alpha}{\alpha+D/\delta},
\qquad
\text{with} \quad 
(p,\alpha,D,\delta) \equiv (p(\mathbf{y}),\alpha(\mathbf{y}),D(\mathbf{y}),\delta(\mathbf{y})),
\end{equation}
\emph{or} re-injected at a finite normal distance~$\delta>0$
to the point~$\mathbf{y}-\delta\,\mathbf{n}$,
with complementary probability~$1-p$.
The consistency of this rule can be established below 
through three complementary approaches.

\vspace{0.6em}
\noindent
\textbf{1) Finite-difference discretization of the boundary condition.}\\[-0.2em]
In the vicinity of~$\mathbf{y}\in\partial\Omega$ (locally flattened boundary),
the interior point~$\mathbf{y}-\delta\,\mathbf{n}$ is connected to the boundary
through a normal mesh of step~$\delta$.
The diffusive flux reads
\begin{equation}
-\,D\,\partial_n u(\mathbf{y}) \;\approx\; D\,\frac{u(\mathbf{y})-u(\mathbf{y}-\delta\,\mathbf{n})}{\delta}.
\end{equation}
The Robin-type condition $-\,D\,\partial_n u = \alpha\,(u-u_{\text{ext}})$ then yields, 
to first order in~$\delta$,
\begin{equation}
u(\mathbf{y}) \;=\; \frac{D/\delta}{\,\alpha+D/\delta\,}\,u(\mathbf{y}-\delta\,\mathbf{n})
\;+\; \frac{\alpha}{\,\alpha+D/\delta\,}\,u_{\text{ext}}(\mathbf{y}).
\end{equation}
Probabilistic interpretation of the boundary point:
with probability~$1-p=\frac{D/\delta}{\alpha+D/\delta}$,
the path “jumps” to~$\mathbf{y}-\delta\,\mathbf{n}$;
with probability~$p=\frac{\alpha}{\alpha+D/\delta}$,
it is absorbed.

\vspace{0.6em}
\noindent
\textbf{2) Boundary formulation (second Green’s identity).}\\[-0.2em]
On an \emph{internal half-sphere}~$B^+_\delta(\mathbf y)$
(consisting of the cap~$S_\delta$ inside~$\Omega$ and the disk~$D_\delta$ on~$\partial\Omega$),
the limit $\mathbf x\!\to\!\mathbf y$ from the interior gives
\[
\tfrac{1}{2}u(\mathbf y)
=\!\!\int_{\partial B^+_\delta(\mathbf y)}\!\!
\big[D\,\partial_n G\,u - G\,D\,\partial_n u\big]\,\mathrm d\mathbf z
\;+\;\int_{B^+_\delta(\mathbf y)} G(\mathbf y,\mathbf z)\,s(\mathbf z)\,\mathrm d\mathbf z,
\]
where the factor~$\tfrac{1}{2}$ arises from the boundary jump.
Assuming that~$D$ and~$\alpha$ are locally constant,
and imposing $-D\,\partial_n u=\alpha\,(u-u_{\text{ext}})$ on~$D_\delta$,
the flux–value balance between cap and disk leads,
\emph{to first order in~$\delta$} (neglecting the volumetric term), to
\begin{equation}
u(\mathbf y)\;\simeq\;(1-p)\,\mathds{E}[u(\mathbf Y_{S_\delta})]\;+\;p\,u_{\text{ext}}(\mathbf y),
\qquad 
p=\frac{\alpha}{\,\alpha+D/\delta\,}.
\end{equation}
\emph{Second-order extension (optional).}
If the approximation is extended uniformly to order~$\delta^2$,
the local volumetric contribution provides a correction term,
\begin{equation}
u(\mathbf y)\;\simeq\;(1-p)\,\mathds{E}[u(\mathbf Y_{S_\delta})]\;+\;p\,u_{\text{ext}}(\mathbf y)
\;+\;\frac{\delta^2}{\,2(\,\alpha\delta+D\,)}\,s(\mathbf y),
\end{equation}

\vspace{0.6em}
\noindent
\textbf{3) Reflected process and spatial probabilization.}\\[-0.2em]
In the stochastic formulation, the Robin condition
\(-D\,\partial_n u=\alpha(u-u_{\mathrm{ext}})\)
is encoded, for the reflected process
\begin{equation}
\mathrm d\boldsymbol{\mathcal{X}}_t=\boldsymbol{\nabla}D\mathrm{d}t+\sqrt{2D}\,\mathrm d\boldsymbol{\mathfrak{W}}_t-\mathbf n(\boldsymbol{\mathcal{X}}_t)\,\mathrm dL_t,
\end{equation}
through the multiplicative functional
\begin{equation}
M_t=\exp\!\Big(-\!\int_0^t\beta\,\mathrm dL_s\Big),
\qquad \beta=\alpha/D,
\end{equation}
which represents survival against absorption per unit boundary local time.
At a finite spatial scale~$\delta$, the accumulation of local time resulting from
many microscopic rebounds is grouped into contact episodes, during which a random
amount of local time~$\Delta L$ is accumulated.
Assuming a memoryless detachment from the boundary,
\(\Delta L\) is modeled by an exponential distribution with mean~\(\delta\).
The effective absorption probability per episode is then given by
\begin{equation}
p \;\simeq\;  \mathds E\!\left[1-e^{-\beta\Delta L}\right]
=\int_0^\infty \big(1-e^{-\beta \ell}\big)\frac{1}{\delta}e^{-\ell/\delta}\,\mathrm d\ell
=\frac{\alpha}{\alpha+D/\delta}.
\end{equation}
Accordingly, each contact with~$\partial\Omega$ results in transmission to the exterior
with probability~$p$, or reinjection inside~$\Omega$ at a mean distance~$\delta$
with complementary probability~$1-p$.
This discretized rule preserves the Robin limit as~$\delta\to0$,
while introducing an effective spatial detachment for finite~$\delta$.

\vspace{0.6em}

\noindent
\textbf{Conclusion.}
The three perspectives yield, to first order,
the same effective probability of wall rebound,
but differ in the way this rebound is represented inside the domain~$\Omega$.
Depending on the chosen framework,
it may correspond either to an explicit geometric jump
or to a continuous reflection equivalent in law,
thus providing complementary viewpoints
on the same boundary dynamics.
\end{mdframed}
\label{fig:coherence-paroi-delta}
\par\smallskip
\textbf{Figure \thefigure.} Consistency between approaches for a finite-jump wall rule reproducing a Robin-type boundary condition.
\end{minipage}
\endgroup

\vfill
\clearpage
\twocolumngrid

\subsection{Stopping-time formulation (killed process): $W_1$ as a standard Monte Carlo estimator}

The passage to the stopping-time formulation,
associated with the Brownian process killed at the boundary
(see Box~\ref{fig:green-fk-robin}),
provides a particularly natural framework
for constructing a Monte Carlo estimator.
This representation highlights the recursive structure inherent to the problem:
each encounter with the boundary corresponds to either a reflection or absorption event,
and the solution can then be expressed
as an expectation over all trajectories of the process
up to their effective absorption.
In other words, the so-called \emph{killed-process formulation}
serves as a direct starting point for an algorithmic interpretation,
in which the computation of~$u(\mathbf{x})$ reduces
to the evaluation of a random variable
representing the outcome of the simulated path.

Thus, Eq.~\eqref{eq:u_robin} naturally lends itself
to an immediate algorithmic interpretation in the context of Monte Carlo computation.
When a path hits the boundary at~$\mathbf{y}$,
the quantity~$u(\mathbf{y})$ to be retained
can be expressed as a local expectation defined by a probabilistic rule at~$\mathbf{y}$:
with probability~$p(\mathbf{y})$, one evaluates the exterior contribution~$u_{\mathrm{ext}}(\mathbf{y})$,
whereas with the complementary probability~$1-p(\mathbf{y})$,
the path is re-injected into the solid at~$\mathbf{y}-\delta\mathbf{n}$,
thus continuing the computation.

Based on this description, the essential structure of the standard Monte Carlo estimator
can now be redefined by writing
\begin{equation}
W_1 = W_{1,h} + W_{1,s},
\qquad
u(\mathbf{x}) = \mathds{E}[W_1],
\end{equation}
where the term
\begin{equation}
W_{1,h} = u_{\mathrm{ext}}(\mathbf{X})
\end{equation}
represents the contribution associated with the homogeneous part of the problem (i.e., without volumic source term).
Here, the random variable~$\mathbf{X}$ denotes the position at which the process ultimately exits the solid domain into the exterior medium, after a random number of successive re-injections.
Thus, $W_{1,h}$ assigns to each simulated path the prescribed boundary value~$u_{\mathrm{ext}}$ at the exit point of the path.

The second term, $W_{1,s}$, represents the volumetric contribution associated with the presence of a source term.
At this stage, this random variable is left unspecified, since its treatment generally poses no particular difficulty;
in the case of a piecewise uniform source, as will be shown later, its evaluation even becomes trivial.

\subsection{Multiplicative form (survival functional): $W_{2,h}$ and $W_{2,s}$ as cumulative Monte Carlo estimators}

The multiplicative form of the Brownian process is now considered,
as described in Box~\ref{fig:green-fk-robin},
in which the Robin boundary condition is represented
by an exponential survival factor weighting the contribution of each path.
This representation makes it possible to introduce,
starting from the probabilistic jump model at the wall,
a family of Monte Carlo estimators
characterized by the progressive attenuation of the weight
associated with each path as it undergoes successive interactions with the boundary.
It thus reveals a cumulative view of the process,
in which repeated reflections translate into a continuous decrease
in the statistical contribution of each path,
in direct correspondence with the multiplicative structure
of the Feynman--Kac functional.

\paragraph{Expansion of the iterated kernel.}

From an analytical standpoint, the presence of the term \(u(\mathbf{y}-\delta\mathbf{n})\)
in Eq.~\eqref{eq:u_robin} gives the relation the structure
of an integral equation of the second kind:
\begin{equation}
u(\mathbf{x}) \;=\; F(\mathbf{x}) \;+\; [K u](\mathbf{x}),
\end{equation}
with
\begin{equation}
F(\mathbf{x})
=
\int_{D_\Gamma} p_{\Gamma}(\gamma)\,\mathcal D\gamma
\Big[
p(\mathbf{y})\,u_{\mathrm{ext}}(\mathbf{y})
+
\int_{0}^{\tau(\gamma)} p_{\Xi}(\xi)\,d\xi\,
\frac{s(\mathbf{\gamma}(\xi))}{p_{\Xi}(\xi)}
\Big],
\end{equation}
and
\begin{equation}
[K u](\mathbf{x})
=
\int_{D_\Gamma} p_{\Gamma}(\gamma)\,\mathcal D\gamma
\big[
(1-p(\mathbf{y}))\,u(\mathbf{y}-\delta\mathbf{n})
\big].
\end{equation}
The term~\(F\) gathers the non-recurrent contributions
due to boundary and source terms,
while the operator~\(K\) describes the dependence of~\(u\)
on itself through the reinjection mechanism.

Formally, the double-randomization procedure
amounts to recursively substituting the expression of~\(u\)
into the right-hand side of this equation.
This so-called \emph{iterated-kernel method} yields
a series representation of the solution,
each iteration corresponding to an additional conditional expectation
associated with an extended portion of the path.

In this view, the Monte Carlo algorithm based on double randomization
directly mirrors the analytical structure of the second-kind integral equation:
each simulated path contributes one term of the series,
and the successive reinjections correspond to the successive actions of~\(K\).
The usual convergence conditions on the kernel are well established
and will not be discussed here,
as our purpose is simply to use this framework
as the theoretical foundation for the following developments.

\paragraph{Homogeneous term $W_{2,h}$ (No volumetric source term).}

As already mentioned, the inclusion of a volumetric power term~$s$
requires a specific treatment distinct from that of the boundary conditions.
To emphasize the core idea and streamline the presentation,
this volumetric contribution is temporarily omitted,
and the focus is placed solely on the role of the Robin conditions.
The complete expressions, explicitly including a nonzero source term,
will be given later.

Under these assumptions, the expansion reads:
\begin{widetext}
\begin{equation}
\label{eq:decomposition_chemins}
\begin{aligned}
u(\mathbf{x})
&=
\int_{D_{\Gamma_1}} p_{\Gamma_1}(\gamma_1)\,\mathcal{D}\gamma_1\,
\bigl[
    p(\mathbf{y}_1)\,u_{\mathrm{ext}}(\mathbf{y}_1)\;{\text{\scriptsize (exit at first encounter)}}
\\[-2pt] &\quad
    + \big(1-p(\mathbf{y}_1)\big)\,
      \int_{D_{\Gamma_2}} p_{\Gamma_2}(\gamma_2)\,\mathcal{D}\gamma_2\,
      \bigl[
          p(\mathbf{y}_2)\,u_{\mathrm{ext}}(\mathbf{y}_2)\;{\text{\scriptsize (exit at second encounter)}}
\\[-2pt] &\quad\quad
          + \big(1-p(\mathbf{y}_1)\big)\big(1-p(\mathbf{y}_2)\big)\,
            \int_{D_{\Gamma_3}} p_{\Gamma_3}(\gamma_3)\,\mathcal{D}\gamma_3\,
            \bigl[
                p(\mathbf{y}_3)\,u_{\mathrm{ext}}(\mathbf{y}_3)\;{\text{\scriptsize (exit at third encounter)}}
                + \cdots
            \bigr]
      \bigr]
\bigr].
\end{aligned}
\end{equation}
\end{widetext}

with
\begin{equation}
\mathbf{y}_i \equiv \boldsymbol{\gamma}_i\!\big(\tau(\gamma_i)\big),
\qquad (i = 1,2,3,\dots)
\end{equation}
denoting the position of the $i^{th}$ hit with the boundary.
\noindent
The structure of this expression naturally leads
to a Monte Carlo algorithm consistent with the integral representation
that motivated the estimator~$W_{1,h}$.
A first Brownian sub-path is simulated until it reaches the boundary,
where a Bernoulli variable with parameter~$p(\mathbf{y})$
determines the subsequent evolution of the path:
with probability~$p(\mathbf{y})$, the path is terminated
and weighted by~$u_{\mathrm{ext}}(\mathbf{y})$;
with complementary probability~$1-p(\mathbf{y})$,
it is re-injected at~$\mathbf{y}-\delta\mathbf{n}$, extending its course.

This iterative procedure continues until absorption
and is, in essence, the explicit implementation
of the construction embodied by~$W_{1,h}$.
Each Bernoulli trial represents the choice between
the recurrent and nonrecurrent components of the integral relation~$u = F + Ku$,
while the successive reinjections materialize,
in the language of stochastic trajectories,
the implicit iterative expansion of the solution.


Adopting the multiplicative form of the Brownian process
opens the way to a radical redefinition of the statistical estimator.
Rather than considering a process that terminates randomly at each impact
with probability~\(p(\mathbf{y})\),
the continuity of the path is now enforced:
it is systematically re-injected into the solid domain,
while its contribution to~$u_{\mathrm{ext}}$
is weighted by the exit probability.
The solution can thus be interpreted as a weighted accumulation
of all successive contributions arising from wall interactions,
each impact replacing the possibility of termination
by a multiplicative factor included in the global weight of the path.

\medskip

\noindent
Once this principle is stated, its analytical transcription follows naturally:
one simply retains the previous structure
while explicitly emphasizing the succession of independently sampled
Brownian sub-paths, each representing the segment of path
between two consecutive interactions with the boundary.
Within this framework, the solution can be expressed as:
\begin{widetext}
\begin{equation}
\label{eq:developpement_trois_rencontres}
\begin{aligned}
u(\mathbf{x})
&=
\Big(
  \int_{D_{\Gamma_1}} p_{\Gamma_1}(\gamma_1)\,\mathcal{D}\gamma_1\,
  \int_{D_{\Gamma_2}} p_{\Gamma_2}(\gamma_2)\,\mathcal{D}\gamma_2\,
  \int_{D_{\Gamma_3}} p_{\Gamma_3}(\gamma_3)\,\mathcal{D}\gamma_3\,
  \cdots
\Big)
\\ &\qquad\times
\Big[
    p(\mathbf{y}_1)\,u_{\mathrm{ext}}(\mathbf{y}_1) 
    \;\;{\scriptsize\text{(contribution from the first encounter)}}
\\ &\qquad\quad
  + \big(1-p(\mathbf{y}_1)\big)\,p(\mathbf{y}_2)\,u_{\mathrm{ext}}(\mathbf{y}_2) 
    \;\;{\scriptsize\text{(contribution from the second encounter)}}
\\ &\qquad\quad
  + \big(1-p(\mathbf{y}_1)\big)\big(1-p(\mathbf{y}_2)\big)\,p(\mathbf{y}_3)\,u_{\mathrm{ext}}(\mathbf{y}_3) 
    \;\;{\scriptsize\text{(contribution from the third encounter)}}
  + \cdots
\Big].
\end{aligned}
\end{equation}
\end{widetext}

It is clear from this expression that the decomposition
into first-return events generates an infinite sequence of trajectories,
independent of any effective absorption.
Along this sequence, the total weight appears as a sum of contracting terms:
the $k^{th}$ contribution is attenuated by the product of probabilities
accumulated over the $k$ preceding wall interactions,
so that the series of weights decays geometrically (to first order) and remains summable.
In this representation, what previously corresponded
to an exit at the $k^{th}$ encounter
is now replaced by the cumulative sum of the first~$k$ contributions,
each accounting for the partial weighting associated
with successive interactions of the process with the boundary.

The compact form of this decomposition leads to the following expression for the solution:
\begin{widetext}
\begin{equation}
\label{eq:forme_generale_rencontres}
u(\mathbf{x})
=
\left(
\prod_{i=1}^{\infty}
\int_{D_{\Gamma_i}} p_{\Gamma_i}(\gamma_i)\,\mathcal{D}\gamma_i
\right)
\left[
\sum_{k=1}^{\infty}
\left(
\prod_{j=1}^{k-1} \big(1-p(\mathbf{y}_j)\big)
\right)
p(\mathbf{y}_k)\,u_{\mathrm{ext}}(\mathbf{y}_k)
\right]
\end{equation}
\end{widetext}

\noindent
where, by convention,
\begin{equation}
\prod_{j=1}^{0}(\cdot) = 1.
\end{equation}

This formulation naturally defines the new estimator~$W_{2,h}$:
\begin{equation}
W_{2,h} = 
\sum_{k=1}^{\infty}
\left(
\prod_{j=1}^{k-1} \big(1-p(\mathbf{Y}_j)\big)
\right)
p(\mathbf{Y}_k)\,u_{\mathrm{ext}}(\mathbf{Y}_k),
\label{eq:W2h_final}
\end{equation}
such that
\begin{equation}
u(\mathbf{x}) = \mathds{E}[W_{2,h}],
\end{equation}
where the random variables~$\mathbf{Y}_k$
denote the ordered sequence of impact points
of the path with the boundary.

\paragraph{Including a piecewise uniform source term.}

The contribution of a volumetric source term~\(s(\mathbf{x})\) is now introduced,
as originally formulated in the Poisson equation
to be solved.
Relying on the previous expressions (see, for instance, Eq.~\ref{eq:u_robin}),
it is noted that for each Brownian subspace~\(D_{\Gamma_i}\),
the contribution associated with the source term, denoted~\(u_{S_i}\),
can be written in the form of an expectation:
\begin{equation}
u_{S_i}
\;=\;
\int_{D_{\Gamma_i}} 
p_{\Gamma_i}(\gamma_i)\,\mathcal{D}\gamma_i
\int_0^{\tau(\gamma_i)} 
p_\Xi(\xi)\,d\xi\,
\frac{s\!\big(\boldsymbol{\gamma}_i(\xi)\big)}{p_\Xi(\xi)}.
\end{equation}

In the absence of specific assumptions about the spatial structure of~$s$,
one simply introduces a random variable~$\Xi$
defined over~$[0,\,\tau(\gamma_i)]$ and distributed according to an arbitrary density~$p_\Xi$,
so that the path integral can be estimated from a single realization.
This freedom of choice preserves the generality of the formalism,
but it may lead to a strong dependence of the estimator’s variance
on the particular structure of~$p_\Xi$:
an unsuitable choice of this density, while preserving theoretical accuracy,
may induce significant numerical inefficiencies.

The practically important case, very common in applications,
in which the volumetric source term~\(s(\mathbf{x})\)
is piecewise uniform is now considered.
The domain~$\Omega$ is assumed to be decomposed into~$n$ distinct subregions~$\Omega_m$
($m = 1, \dots, n$),
within which the volumetric power density takes a constant value~$s_m$
and vanishes elsewhere.
In other words,
\begin{equation}
s(\mathbf{x}) =
\begin{cases}
s_m, & \text{if } \mathbf{x} \in \Omega_m,\\[4pt]
0, & \text{otherwise.}
\end{cases}
\end{equation}

In this case, the contribution of the source term
for a sub-path~$\gamma_i \in D_{\Gamma_i}$ reads:
\begin{equation}
u_{S_i}
\;=\;
\int_{D_{\Gamma_i}}
p_{\Gamma_i}(\gamma_i)\,\mathcal{D}\gamma_i
\int_0^{\tau(\gamma_i)}
s\big(\boldsymbol{\gamma}_i(\xi)\big)\,d\xi.
\end{equation}

Since~$s(\boldsymbol{x})$ is constant within each subregion~$\Omega_m$,
the factor~$s_m$ can be taken out of the integral,
and one can introduce the notion of the
\emph{residence time} of the path~$\gamma_i$ in region~$\Omega_m$,
denoted~$\tau_m(\gamma_i)$, defined as
\begin{equation}
\tau_m(\gamma_i)
\;=\;
\int_0^{\tau(\gamma_i)} 
\mathds{1}_{\Omega_m}\!\big(\boldsymbol{\gamma}_i(\xi)\big)\,d\xi,
\end{equation}
where~$\mathds{1}_{\Omega_m}$ denotes the indicator function of~$\Omega_m$,
equal to~1 when the path lies inside this region and~0 otherwise.

Thus, the source contribution can be written simply as
\begin{equation}
u_{S_i}
\;=\;
\int_{D_{\Gamma_i}}
p_{\Gamma_i}(\gamma_i)\,\mathcal{D}\gamma_i
\Bigg(\sum_{m=1}^{n} s_m\,\tau_m(\gamma_i)\Bigg),
\end{equation}
which can be rewritten as
\begin{equation}
u_{S_i}
\;=\;
\mathds{E}\!\left[ \sum_{m=1}^{n} s_m\,T_m(\Gamma_i)\right],
\end{equation}
where \(T_m(\Gamma_i)\) denotes the random variable
corresponding to the \emph{residence time} of the stochastic path~\(\Gamma_i\)
within the volumetric region~\(\Omega_m\).

\medskip
From this formulation, it is natural to define the random variable \(W_2\) associated with the solution \(u(\mathbf{x})\).
The estimator \(W_2\) is conveniently decomposed into two contributions.
The first one, denoted \(W_{2,h}\) and already introduced above at Eq.~\eqref{eq:W2h_final}, corresponds to the homogeneous problem and involves only boundary contributions.
The second one, denoted \(W_{2,s}\), accounts for the effect of volumetric sources, which are assumed to be piecewise constant.

More precisely, the source-related contribution \(W_{2,s}\) is defined as
\begin{equation}
\label{eq:W2s}
W_{2,s}
=
\sum_{k=1}^{\infty}
\left(
  \prod_{j=1}^{k-1} \big(1-p(\mathbf{Y}_j)\big)
\right)
\sum_{m=1}^{n} s_m\,T_m(\Gamma_k),
\end{equation}
while the full estimator is given by the decomposition
\begin{equation}
\label{eq:W2}
W_2 = W_{2,h} + W_{2,s}.
\end{equation}
so that, in the general case including volumetric sources, the solution reads
\begin{equation}
u(\mathbf{x}) = \mathds{E}[W_{2}].
\end{equation}

\paragraph{Comment on the symbolic form.}

The obtained formulation \eqref{eq:forme_generale_rencontres} naturally separates two types of dependencies in the solution:
a linear dependence on the external value~$u_{\mathrm{ext}}$ imposed at the boundary,
and a subtler one on the exchange coefficient~$\alpha$ (see \eqref{eq:robin}).
Owing to the linear nature of the diffusion equation,
$u_{\mathrm{ext}}$ acts as a source term in the sense of Green’s theory:
the solution~$u(\mathbf{x})$ follows from it through a linear operator,
and each boundary point contributes proportionally
to the response inside the domain.
The field~$\alpha(\mathbf{y})$, on the other hand, does not play an additive role
but an operational one:
it appears directly in the boundary condition
and in the very definition of the integral operator associated with the problem.
Hence, the dependence on~$u_{\mathrm{ext}}$ is formally trivial,
whereas the dependence on~$\alpha$ is functional and nonlinear,
as it governs how exchanges occur across the interface.

In classical symbolic approaches, a variation of the field~$\alpha$
is generally handled through a change of probability measure
on the path space \cite{Penazzi_2024}.
In other words, the Brownian trajectories between two successive impacts
are preserved, but the probability density used for sampling them
is modified, in the spirit of importance sampling.
A reference distribution is then chosen for a fixed value~$\alpha_{\mathrm{ref}}$,
and the statistical weights are corrected
by the ratio of probabilities corresponding
to the new values of~$\alpha$.
Although exact in principle, this procedure often leads to a significant
increase in variance:
the path space is no longer explored according to the distribution
that naturally balances the contributions,
but according to a reference density that can strongly
misalign the individual weights.
As a result, the estimator variance becomes amplified,
and repeated evaluations for different values of~$\alpha$
tend to be both costly and numerically unstable.

The symbolic form introduced here, as illustrated by the structure of the estimator~$W_{2,s}$,
makes it possible to overcome this difficulty.
By considering a single representative sample of paths,
each composed of a finite number of sub-paths between successive contacts
with the boundary,
one can retain all the relevant information:
the ordered sequence of impact points~$\{\mathbf{y}_i\}$
and the residence times~$\{\tau_{m,i}\}$ in each volumetric region.
From these data alone, the value of~$u(\mathbf{x})$
can subsequently be re-evaluated for any pair of fields~$(\alpha,\,u_{\mathrm{ext}})$
through a simple symbolic reinterpretation of the expression of~$W_{2,s}$.
The stochastic computation is thus performed only once,
and the parametric dependence can be reconstructed \textit{a posteriori}.

This capacity for symbolic recombination endows the estimator with a hybrid role:
it becomes both a theoretical tool,
allowing one to analyze the sensitivity of the solution to variations in~$\alpha$,
and a computational instrument,
suitable for integration into hybrid statistical–deterministic coupling schemes
(\textit{e.g} when the exchange coefficient $\alpha$ is computed through deterministic methods \cite{Schoetter_2026}).
For a given configuration, the variance of the estimator
can then be evaluated according to the standard rules
of Monte Carlo methods,
which makes it a representation that is simultaneously compact,
reusable, and numerically robust, as discussed in the following.

\section{Statistical Properties of the Estimators $W_{2,h}$ and $W_{2,s}$}\label{sec:4}
\setcounter{paragraph}{0}

As emphasized in the previous section, the variance of Monte Carlo estimators is a central issue, both from a theoretical perspective and because of its impact on computational cost. In the study settings considered here, the standard estimator $W_1$ typically exhibits severe operational limitations when exit probabilities become small, as the associated sample paths become extremely long (as the path continues until an exit at the boundary). 
In this section, the statistical properties of the estimators \(W_{2,h}\) and \(W_{2,s}\)
are analyzed, with a particular focus on their variance in these challenging regimes.

Before proceeding with the variance analysis,
the assumptions under which the results are derived are recalled. We will start by considering the simplifying assumption that the function $p(\mathbf{Y})$ (the probability that the path terminates at $\mathbf{Y}$ on the boundary) is uniform, i.e.,  
\begin{equation}
p(\mathbf{Y}) = p.
\end{equation}
This allows us to present the reasoning in a more transparent way. The general case, where $p(\mathbf{Y})$ satisfies  
\begin{equation}
\label{eq:encadrement_p}
\lambda\, p_{\max} \leq p(\mathbf{Y}) \leq p_{\max}, \qquad \text{with } \lambda \in ]0,1],
\end{equation}
leads to analogous conclusions. 
For clarity, we indicate the corresponding results in the general case at each step, while the full technical proofs are deferred to Appendices B and C.

Similarly, the external contribution $u_{\mathrm{ext}}(\mathbf{Y})$ is assumed to be bounded as
\begin{equation}
u_{\mathrm{ext}}(\mathbf{Y}) \in [u_{\min},\, u_{\max}],
\qquad \text{with } 0 < u_{\min} < u_{\max}.
\end{equation}

\paragraph{{Variance of the estimator $W_{2,h}$}}

The estimator \(W_{2,h}\) is first considered in a setting without volume source.
Using the representation of $W_{2,h}$ given in Eq.~\eqref{eq:W2h_final}, its variance can be written as:
\begin{equation}
\label{eq:W2h_variance}
\mathds{V}(W_{2,h})
=
\sum_{k=1}^{\infty}\mathds{V}(X_k)
+ 2 \sum_{k=1}^{\infty}\sum_{m=k+1}^{\infty} \text{Co}\mathds{V}(X_k,X_m).
\end{equation}
where
\begin{equation}
X_k =
\left(
\prod_{j=1}^{k-1} \bigl(1 - p(\mathbf{Y}_j)\bigr)
\right)
p(\mathbf{Y}_k)\, u_{\mathrm{ext}}(\mathbf{Y}_k).
\end{equation}
Assuming, as previously stated, that the exit probability is uniform, the first term in Eq.~\eqref{eq:W2h_variance} admits the upper bound
\begin{equation}
\sum_{k=1}^{\infty}\mathds{V}(X_k)
\leq
\sum_{k=1}^{\infty} p^2 \bigl(1-p\bigr)^{2k-2}
\mathds{V}\!\bigl(u_{\mathrm{ext}}(\mathbf{Y}_k)\bigr)
\end{equation}
Since $\mathds{V}\!\bigl(u_{\mathrm{ext}}(\mathbf{Y}_k)\bigr)$ is bounded :
\begin{equation}
\sum_{k=1}^{\infty} p^2 \bigl(1- p\bigr)^{2k-2}
=
\frac{p}{(2- p)}
\underset{p\to 0}{\sim}
\frac{p}{2}.
\end{equation}
Hence, the above bound is first order in $p$ and therefore tends to zero as the exit probabilities $p(\mathbf{Y})$ vanish, whereas this limit leads to pathological behaviour for the standard estimator $W_1$, with extremely long paths.

The second term in Eq.~\eqref{eq:W2h_variance}, corresponding to the covariance sum,
is now considered.
Its analysis relies on the fact that the reinjection procedure induces a Markov chain on the boundary $\partial \Omega$ satisfying a uniform Doeblin condition.

Following the reinjection procedure described above,
the sequence of successive boundary hitting points generated by the construction of Brownian paths
is considered.
This sequence naturally defines a Markov chain $(\mathbf{Y}_k)_{k\ge0}$ taking values on the boundary $\partial \Omega$.
Starting from a boundary point $\mathbf{Y}_k\in\partial \Omega$, a new Brownian path is initiated from the corresponding reinjection point $\mathbf{Y}_k^{\,\delta}\in D_o$, located at a fixed distance $\delta>0$ from the boundary.
The Brownian motion is then continued until it reaches the boundary again, and the corresponding hitting location defines the next state $\mathbf{Y}_{k+1}$.

Conditionally on $\mathbf{Y}_k=\mathbf{x}$, the distribution of $\mathbf{Y}_{k+1}$ coincides with the harmonic measure associated with Brownian motion started from the reinjection point $\mathbf{x}^{\,\delta}$.
This harmonic measure admits a density with respect to the surface measure $\sigma$ on $\partial \Omega$, given by the Poisson kernel.
Since the domain $D_o$ is bounded with sufficiently regular boundary and the reinjection distance $\delta$ is fixed and strictly positive, this density is continuous and uniformly bounded from below on $\partial \Omega\times\partial \Omega$.
As a consequence, the transition kernel of the chain uniformly dominates a fixed reference measure on $\partial \Omega$, and the Markov chain $(\mathbf{Y}_k)$ satisfies Doeblin’s condition \cite{meyn2012markov,Lachieze-Rey-Markov-Chains}.
From an intuitive point of view, Doeblin’s condition expresses the fact that, due to reinjection at a positive distance from the boundary, a Brownian path has a uniformly positive probability of reaching any given portion of the boundary, independently of the previous impact location.

As a consequence, the Markov chain $(\mathbf{Y}_k)$ admits a unique invariant distribution and loses the memory of its initial condition at an exponential rate.
In the present setting, Doeblin’s condition implies the existence of positive real number $C_D$ and $\rho\in]0,1[$ such that for \(m > k\):
\begin{equation}
\bigl|\text{Co}\mathds{V}\!\bigl(u_{\mathrm{ext}}(\mathbf{Y}_k),\,u_{\mathrm{ext}}(\mathbf{Y}_m)\bigr)\bigr|
\;\le\;
C_D\,\rho^{\,m-k}.
\end{equation}
The second term in Eq.~\eqref{eq:W2h_variance} can be bounded as follows:
\begin{equation}
\begin{aligned}
&\left|\sum_{k=1}^{\infty}\sum_{m=k+1}^{\infty} \text{Co}\mathds{V}(X_k,X_m)\right| 
\\[2pt]
&\le \sum_{k=1}^{\infty}p^2 (1-p)^{k-1}\sum_{m=k+1}^{\infty} \left|\text{Co}\mathds{V}(u_{\mathrm{ext}}(\mathbf{Y}_k),u_{\mathrm{ext}}(\mathbf{Y}_m))\right|    
\end{aligned}
\end{equation}
Doeblin’s condition ensures the convergence of the second sum, and one finally obtains
\begin{equation}
\sum_{k=1}^{\infty}
\sum_{m=k+1}^{\infty}
\big|\text{Co}\mathds{V}(X_k,X_m)\big|
\le
C\,p,
\end{equation}
with a constant $C$ independent of $p$.

Combining this estimate with the bound obtained for the variance term,
the following conclusion is reached, which constitutes the main result of this paragraph:
\begin{equation}
\label{eq:majfinal_variance}
\mathds{V}(W_{2,h}) \le K\,p,
\end{equation}
where $K>0$ is a constant independent of $p$. The same behavior can be obtained in the general case of a non-uniform function $p(\mathbf{Y})$, by simply replacing $p$ with $p_{\max}$ and with a different constant $K'$. 

It is thus obtained that the variance of the estimator \(W_{2,h}\)
vanishes in the asymptotic regime where the exit probabilities tend to zero. Since the expectation of $W_{2,h}$ is the solution $u(\mathbf{x})$ without sources, which is bounded, we can therefore write :

\begin{equation}
\frac{\sqrt{\mathds{V}(W_{2,h})}}{\mathds{E}(W_{2,h})}
\le
C'\,\sqrt{p},
\end{equation}
where $C'$ is a constant independent of $p$. Or in the general case of a non-uniform function $p(\mathbf{Y})$ :
\begin{equation}
\frac{\sqrt{\mathds{V}(W_{2,h})}}{\mathds{E}(W_{2,h})}
\le
C''\,\sqrt{p_{max}},
\end{equation}
where $C''$ is a constant independent of $p_{max}$.

This behavior is remarkable and sharply contrasts with that of the estimator $W_{1,h}$. In the latter case, the partial reflection of the Brownian motion prevents strict ergodicity, which is only gradually recovered as the exit probabilities decrease. In this limit, the distribution of exit locations becomes nearly uniform on the boundary, and the variance of $W_{1,h}$ converges to that of the associated geometric sampling of $u_{\mathrm{ext}}$. Except in the degenerate situation where this distribution is itself uniform, there is therefore no reason for the variance of $W_{1,h}$ to vanish.
By contrast, the favorable asymptotic behavior of $W_{2,h}$ in the rare-exit limit originates from the geometric decay of the weights accumulated at successive boundary interactions. This decay provides an intrinsic damping mechanism that enforces the convergence of the variance to zero as $p(\mathbf{Y}) \to 0$, and constitutes a key structural distinction between the estimators $W_{2,h}$ and $W_{1,h}$.

\paragraph{Variance of the estimator $W_{2,s}$}

The contribution \(W_{2,s}\) associated with the presence of a source inside the domain
is now considered.
For clarity, and without loss of generality for the present discussion,
the case of a spatially uniform source distributed over the whole volume is considered.
In this situation, Eq.~\eqref{eq:W2s} reduces to
\begin{equation}
W_{2,s}
=
\sum_{k=1}^{\infty}
\left(
  \prod_{j=1}^{k-1} \big(1-p(\mathbf{Y}_j)\big)
\right)
T(\Gamma_k),
\end{equation}
where $\mathbf{Y}_j$ denotes the position of the $j$-th impact on the boundary and $T(\Gamma_k)$ is the time elapsed between the $(k-1)$-th and $k$-th boundary hits.

A lower bound for the mean value of \(W_{2,s}\) is now derived.
Taking the expectation, one writes
\begin{equation}
\mathds{E}(W_{2,s})
=
\sum_{k=1}^{\infty}
\mathds{E}
\left[
\left(
  \prod_{j=1}^{k-1} \big(1-p(\mathbf{Y}_j)\big)
\right)
\mathds{E}\!\left(T(\Gamma_k)\mid \mathbf{Y}_{k-1}\right)
\right].
\end{equation}
Since the particle is reinjected at a fixed distance $\delta>0$ from the boundary after each impact, the mean time to the next boundary hit is strictly positive.
More precisely, there exists a constant $m_->0$, independent of $k$, such that
\begin{equation}
\mathds{E}\!\left(T(\Gamma_k)\mid \mathbf{Y}_{k-1}\right)\ge m_- .
\end{equation}
Moreover, using the uniform function $p(\mathbf{Y}_j) = p$ :
\begin{equation}
\mathds{E}(W_{2,s})
\ge
m_-
\sum_{k=1}^{\infty} (1-p)^{k-1}
=
\frac{m_-}{p}.
\end{equation}
The fluctuations of \(W_{2,s}\) are now considered.
Introducing the weighted flight-time contributions (\-textit{i.e} the contribution of the $k^{th}$ incursion in the volume between two surface hits)
\begin{equation}
A_k \equiv \left(\prod_{j=1}^{k-1}\big(1-p(\mathbf Y_j)\big)\right) T(\Gamma_k),
~~\text{so that}~~
W_{2,s}=\sum_{k=1}^\infty A_k,
\end{equation}
the variance \(\mathds{V}(W_{2,s})\) is estimated using the fact that the boundary-hit process
\((\mathbf Y_k)\) satisfies a Doeblin condition, implying short-range correlations along the sequence
\((A_k)\).
In particular, there exists a constant $C_D<\infty$ (independent of $p$) such that for any $n$,
\begin{equation}
\mathds{V}\!\left(\sum_{k=1}^{\infty} A_k\right)\le C_D \sum_{k=1}^{\infty} \mathds{E}(A_k^2).
\label{eq:VarSumBound}
\end{equation}

Besides, the second moment of the inter-hit times can be bounded, for instance by taking the largest encompassing sphere, so that
$\mathds{E}\!\left(T(\Gamma_k)^2 \mid \mathbf Y_{k-1}\right)\le s_+$ 
and thus:

\begin{equation}
\mathds{E}(A_k^2)
\le
s_+\,(1- p)^{2(k-1)}.
\label{eq:Ak2Bound}
\end{equation}
Summing Eq.~\eqref{eq:Ak2Bound} over $k$ yields
\begin{equation}
\sum_{k=1}^{\infty} \mathds{E}(A_k^2)
\le
\frac{s_+}{1-(1-p)^2}
\le
\frac{C}{p},
\end{equation}
where $C$ is a constant independent of $p$.
Combining the lower bound on the mean value of $W_{2,s}$ with the above estimate on its variance :
\begin{equation}
\label{eq:varw2sBound}
\frac{\sqrt{\mathds{V}(W_{2,s})}}{\mathds{E}(W_{2,s})}
\le
C\,\sqrt{p},
\end{equation}
where $C$ is a constant independent of $p$. And the same form of bound can also be obtained in the general case of a non-uniform function $p(\mathbf{Y})$ in terms of $\sqrt{p_{\max}}$.
As a consequence, the relative fluctuations of $W_{2,s}$ vanish in the weak-absorption limit $p_{\max}\to0$, in the same way as those of $W_{2,h}$, and unlike $W_1$, whose fluctuations remain bounded. 

\section{Computational Cost for a Prescribed Accuracy of $W_2$}\label{sec:5}

\setcounter{paragraph}{0}
The computational cost associated with the Monte Carlo evaluation of the expectation \(\mathds{E}[W_2]\)
is now addressed. Since $W_2$ is defined through an infinite series, a first issue is the truncation of this series, which must be performed while controlling the induced approximation error. This truncation effect is deterministic and independent of the statistical uncertainty inherent to Monte Carlo sampling.

The computational cost is measured as follows. Let $n_{\mathrm{MC}}$ denote the number of Monte Carlo realizations and $n_c$ the truncation level of the series defining $W_2$, \textit{i.e} the maximum number of hits considered. Each retained term in the series requires the simulation of a trajectory segment between two successive boundary hits. The average computational time of such a segment depends only on the geometry of the domain and is therefore fixed. As a consequence, up to a multiplicative constant independent of $p_{max}$ (see Eq.~\ref{eq:encadrement_p}, in this paragraph we return to the general non-uniform case), the total computational cost, denoted by $\mathcal{C}$, scales as
\begin{equation}
\mathcal{C} \;\propto\; n_{\mathrm{MC}}\, n_c.\label{eq:cost}
\end{equation}

The goal of this section is twofold. First, it is shown how to choose the truncation level
so as to guarantee a prescribed relative accuracy on \(\mathds{E}[W_2]\).
Second, it is proved that, once the truncation error is fixed and controlled,
the computational cost required to reach a prescribed level of Monte Carlo uncertainty
remains uniformly bounded as \(p_{max} \to 0\).
This property is a key feature of the estimator \(W_2\),
and stands in sharp contrast with standard estimators of the form \(W_1\),
whose computational cost typically grows like \(1/p_{max}\), smaller escape probabilities resulting in longer paths.

As in the previous sections, the analysis of the two components \(W_{2,h}\) and \(W_{2,s}\)
is distinguished, since the mechanisms used to control the truncation effects
are of a different nature.
The truncation of $W_{2,h}$ relies on the boundedness of the associated contributions, whereas the truncation of $W_{2,s}$ is more delicate and requires a specific control based on moment estimates.

\paragraph{Homogeneous component $W_{2,h}$}

The truncation of the homogeneous component $W_{2,h}$ can be handled directly by a trivial upper bound on each term of the series. Denoting by $\mathrm{Res}_{2,h}^{(n_c)}$ the residue after truncation at level $n_c$, and with $u_{\max}$ the upper bound of $u_{ext}$, one obtains using Eq.~\eqref{eq:encadrement_p}
\begin{equation}
\mathrm{Res}_{2,h}^{(n_c)}
\;\le\;
u_{\max}
\sum_{k=n_c+1}^\infty (1-\lambda p_{\max})^{k-1}
=
\frac{u_{\max}}{\lambda p_{\max}}(1-\lambda p_{\max})^{n_c}.
\end{equation}
The residue therefore decays geometrically with $n_c$, which allows one to choose the truncation level so as to guarantee a prescribed relative accuracy on $W_{2,h}$.

Let $\varepsilon>0$ be given. Using the pointwise bound derived above and the inequality $W_{2,h}\le u_{\max}$, one obtains
\begin{equation}
\frac{\mathrm{Res}_{2,h}^{(n_c)}}{W_{2,h}}
\;\le\;
\frac{1}{\lambda p_{\max}}(1-\lambda p_{\max})^{n_c}.
\end{equation}
Hence, the relative truncation error is smaller than $\varepsilon$ as soon as
\begin{equation}
(1-\lambda p_{\max})^{n_c} \le \lambda p_{\max}\,\varepsilon,
\end{equation}
or equivalently,
\begin{equation}
n_c \ge \frac{\ln(\lambda p_{\max}\varepsilon)}{\ln(1-\lambda p_{\max})}.\label{eq:nc}
\end{equation}
This condition shows that one can enforce an arbitrarily small relative accuracy $\varepsilon$ by increasing $n_c$. Moreover, it implies the asymptotic scaling
\begin{equation}
n_c = \mathcal{O}\!\left(\frac{|\ln \varepsilon|}{p_{\max}}\right)
\qquad \text{as } \varepsilon\to 0 \text{ and } p_{\max}\to 0,
\end{equation}
highlighting a logarithmic dependence on the prescribed accuracy and a linear dependence on $1/p_{\max}$.

As in any Monte Carlo method, prescribing a target relative statistical uncertainty determines the required number of realizations through the variance of the estimator. In the present setting, this number is proportional to $\mathds{V}(W_{2,h})$. Since it has been shown that \(\mathds{V}(W_{2,h})\) decays linearly with the upper bound of the exit probability \(p_{\max}\) as \(p_{\max} \to 0\),
the number of Monte Carlo realizations required to achieve a fixed relative uncertainty
decreases proportionally to \(p_{\max}\).
 
Recalling that the computational cost satisfies $\mathcal{C}\propto n_{\mathrm{MC}}\,n_c$ and that the truncation level scales as $n_c=\mathcal{O}(|\ln\varepsilon|/p_{\max})$, one obtains
\begin{equation}
\mathcal{C}=\mathcal{O}(|\ln\varepsilon|),
\end{equation}
for a prescribed relative statistical uncertainty and a prescribed truncation accuracy $\varepsilon$. In particular, the computational cost associated with the estimator $W_{2,h}$ becomes asymptotically independent of $p_{\max}$ as $p_{\max}\to 0$.

\paragraph{Source component $W_{2,s}$}

The situation is fundamentally different for the source component $W_{2,s}$. In this case, the residue after truncation at level $n_c$ cannot be directly bounded in a deterministic way, since the expression of $W_{2,s}$ involves the random variable corresponding to the time elapsed between two successive boundary impacts, which is not bounded by definition. One could therefore adopt a probabilistic approach and control the probability that a given upper threshold is exceeded during the Monte Carlo simulation. 
This route is not followed here, as the objective is to characterize the average computational behavior of the estimator.
Consequently, the analysis is carried out at the level of the expectation of the truncation residue.

Let $\mathrm{Res}_{2,s}^{(n_c)}$ denote the truncation residue of $W_{2,s}$ at level $n_c$. Using the uniform bound $\sup_k \mathds{E}[T(\Gamma_k)] \le m_+$ :
\begin{equation}
\begin{aligned}
\mathds{E}\!\left[\mathrm{Res}_{2,s}^{(n_c)}\right]
&\le
\frac{m_+}{\lambda p_{\max}}(1-\lambda p_{\max})^{n_c},\\
\mathds{E}[W_{2,s}]
&\le
\frac{m_+}{\lambda p_{\max}}.
\end{aligned}
\end{equation}

Consequently, the relative truncation error is bounded by
\begin{equation}
\frac{\mathds{E}\!\left[\mathrm{Res}_{2,s}^{(n_c)}\right]}{\mathds{E}[W_{2,s}]}
\;\le\;
(1-\lambda p_{\max})^{n_c}.
\end{equation}
Given a prescribed relative accuracy $\varepsilon>0$, it is therefore sufficient to choose $n_c$ such that
\begin{equation}
(1-\lambda p_{\max})^{n_c} \le \varepsilon,
\end{equation}
or equivalently,
\begin{equation}
n_c \ge \frac{\ln \varepsilon}{\ln(1-\lambda p_{\max})}.
\end{equation}
This shows that one can achieve arbitrarily small $\varepsilon$ by increasing $n_c$, and that the truncation level scales logarithmically with the prescribed accuracy.

As in the homogeneous case, this condition shows that one can enforce an arbitrarily small relative accuracy $\varepsilon$ by increasing $n_c$. Moreover, it yields the same asymptotic scaling,
\begin{equation}
n_c = \mathcal{O}\!\left(\frac{|\ln \varepsilon|}{p_{\max}}\right)
\qquad \text{as } \varepsilon\to 0 \text{ and } p_{\max}\to 0,
\end{equation}
thereby exhibiting a logarithmic dependence on the prescribed accuracy and a linear dependence on $1/p_{\max}$.

It is concluded that the computational cost analysis for the source component \(W_{2,s}\)
is identical to that of the homogeneous component.
Indeed, it has been shown in Eq.~\ref{eq:varw2sBound} that the relative variance of \(W_{2,s}\)
decays linearly with \(p_{\max}\) as \(p_{\max} \to 0\).
As a consequence, for a prescribed level of statistical uncertainty, the number of Monte Carlo realizations required to estimate $\mathds{E}[W_{2,s}]$ scales proportionally to $p_{\max}$. Combined with the logarithmic dependence of the truncation level on the prescribed accuracy, this yields the same asymptotic behavior as in the homogeneous case. In particular, the computational cost remains invariant with respect to $p_{\max}$ for small exit probabilities, and depends only logarithmically on the truncation accuracy $\varepsilon$.

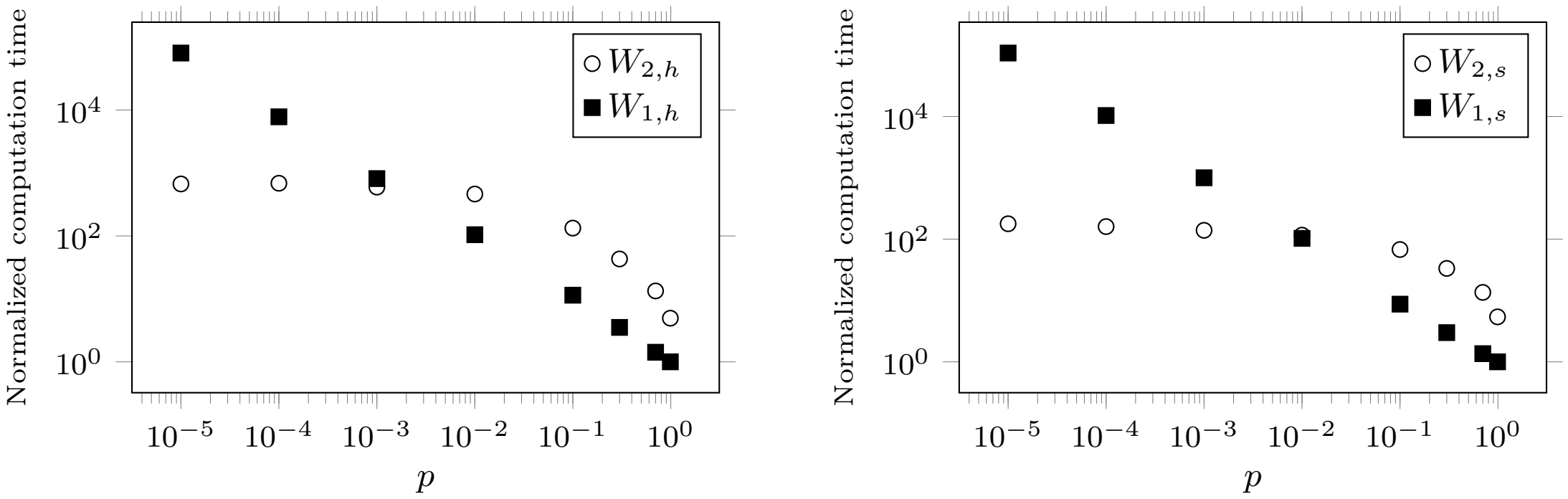
\begin{figure*}[t]
\centering

\begin{tikzpicture}

\begin{loglogaxis}[
    name=plotA,
    width=7cm,
    height=5cm,
    xlabel={$p$},
    ylabel style={font=\scriptsize},
    ylabel={Normalized computation time},
    tick align=outside,
    tick label style={font=\footnotesize},
    legend pos=north east,
    legend style={draw=black, fill=white},
    mark size=2pt,
]

\addplot[only marks, mark=o]
table[
    col sep=space,
    x=p,
    y expr={(\thisrow{n_real}*\thisrow{n_iter_par_real})/\refvalSansSource)}
] {data_sans_source_p_0.25_cube.txt};

\addlegendentry{$W_{2,h}$}

\addplot[only marks, mark=square*]
table[
    col sep=space,
    x=p,
    y expr={(\thisrow{n_real_WoS}*\thisrow{n_iter_par_WoS})/\refvalSansSource)}
] {data_sans_source_p_0.25_cube.txt};

\addlegendentry{$W_{1,h}$}

\end{loglogaxis}

\begin{loglogaxis}[
    at={(plotA.outer east)},
    anchor=outer west,
    xshift=0.8cm,
    width=7cm,
    height=5cm,
    xlabel={$p$},
    ylabel style={font=\scriptsize},
    ylabel={Normalized computation time},
    tick align=outside,
    legend pos=north east,
    tick label style={font=\footnotesize},
    legend style={draw=black, fill=white},
    mark size=2pt,
]

\addplot[only marks, mark=o]
table[
    col sep=space,
    x=p,
    y expr={(\thisrow{n_real}*\thisrow{n_iter_par_real})/\refvalSource}
] {data_source_500_3000_p_0.25_cube.txt};

\addlegendentry{$W_{2,s}$}

\addplot[only marks, mark=square*]
table[
    col sep=space,
    x=p,
    y expr={(\thisrow{n_real_WoS}*\thisrow{n_iter_par_WoS})/\refvalSource}
] {data_source_500_3000_p_0.25_cube.txt};

\addlegendentry{$W_{1,s}$}

\end{loglogaxis}

\end{tikzpicture}

\caption{
Normalized Monte Carlo computation time for the cube test case as a function of
the boundary absorption probability $p=p_\text{min}=p_\text{max}$ with $\lambda=1$ and $\varepsilon=10^{-8}$. $n_c$ satisfies equation \eqref{eq:nc}. The detector is located inside the
cube at a position corresponding to one quarter of the side length from each
face. The homogeneous and source contributions are shown separately for the
standard estimator \(W_1\) and the cumulative estimator \(W_2\). All computation
times are normalized by the time required for the first simulation point,
}
\label{fig:normalized_computation_time}
\end{figure*}

To complement the asymptotic analysis, Fig.~\ref{fig:normalized_computation_time} reports the computational cost of the estimators $W_1$ and $W_2$ for a representative Monte Carlo experiment performed on a cubic domain. The computational cost is measured by $\mathcal{C}$ \eqref{eq:cost}. This quantity is normalized by the smallest computational cost among the simulations shown in the figure.

The cubic geometry is chosen only as a representative benchmark and is not intended to exhibit any geometry-specific behavior. Its sole purpose is to provide a common setting for comparing the computational complexity of the two estimators. The numerical results are fully consistent with the asymptotic analysis. As the exit probability decreases, the computational cost of the standard estimator $W_1$ increases significantly, reflecting the growing number of trajectories required to observe absorption events. By contrast, the computational cost of the cumulative estimator $W_2$ remains nearly constant over the same range of parameters, illustrating that the cumulative reformulation removes the small-absorption computational overhead inherent to the standard killed-process estimator.
The intersection between these two curves naturally depends on $\varepsilon$.

\section{Conclusion}
In this work the developments are based on a stationary elliptic framework,
taken as the canonical form of diffusive problems for which Feynman–Kac representations
offer a direct and rigorous probabilistic interpretation.
This choice is not intended to limit the generality of the discussion:
it provides a conceptually unified setting in which to introduce
the core components of the formalism and the analytical structure of the associated estimators.

Within this context, the Robin boundary condition plays a central role.
It encapsulates, at the boundary, the mechanisms of exchange between the domain and its surroundings,
and represents one of the key challenges in the formulation of accurate and computationally robust estimators.
Feynman–Kac formulations and representations in terms of partially reflected Brownian processes
provide a natural framework to describe these mixed interactions,
in which absorption and reflection probabilities jointly weight the paths.

The stationary elliptic problem considered has served as the reference framework
for analyses,
providing explicit expressions for the quantities involved
and a concrete basis for comparing the various forms of Monte Carlo estimators.
Hence, a new class of Monte Carlo estimators has been introduced, that is specifically designed to address the computational difficulties that arise when the boundary exit probability becomes small.

From a probabilistic point of view, it has been shown that both homogeneous and source components of \(W_2\)
exhibit favorable variance properties.
In particular, the relative variance decays linearly with $p_{\max}$ as $p_{\max}\to 0$. As a consequence, for a prescribed level of statistical uncertainty, the number of Monte Carlo realizations required to estimate $\mathds{E}[W_2]$ decreases proportionally to $p_{\max}$. When combined with the logarithmic dependence of the truncation level on the prescribed accuracy, this yields a computational cost that remains uniformly bounded in the small-$p_{\max}$ regime. This behavior stands in sharp contrast with that of standard estimators such as $W_1$, whose cost typically grows like $1/p_{\max}$.

A central contribution of this work is the rigorous control of the truncation error induced by the infinite series defining the estimator. 
It has been shown that achieving a prescribed truncation accuracy
only requires a number of retained terms that grows logarithmically with the tolerance.
This property is closely related to what is observed in classical Walk-on-Spheres–type Monte Carlo methods for the width of the $\varepsilon$-shell, and implies that, in practice, truncation effects can be reduced down to machine precision at a negligible additional cost.

Beyond these complexity considerations, the symbolic structure of the estimator also opens the way to a different perspective on Monte Carlo methods. The formulation naturally separates the linear dependence on the external value $u_{\mathrm{ext}}$ from the functional dependence on the exchange field $\alpha$, which enters the problem through the boundary condition itself. This separation suggests that a single Monte Carlo sampling of Brownian paths (encoded through the sequence of boundary impact points and the associated residence times) may already contain most of the information required to characterize the solution for varying pairs $(\alpha,\,u_{\mathrm{ext}})$.

From this viewpoint, the stochastic simulation need not be repeated systematically for each new parameter configuration. Instead, the symbolic form of the estimator makes it possible to reinterpret, \emph{a posteriori}, the same set of sampled paths for different choices of boundary data or exchange fields. While a full exploitation of this idea requires further investigation, the present formulation provides a natural foundation for Monte Carlo strategies with a symbolic or parametric character.

It is worth noting that a closely related idea has recently been explored in a different physical context. In \cite{villefranque2023functionalized}, the authors introduce a functionalized Monte Carlo formulation for three-dimensional radiative transfer, in which the probabilities associated with surface interactions are governed by surface albedos. In regimes where these probabilities become small, the proposed estimators exhibit behaviors strikingly similar to those analyzed here, including a substantial reduction of variance and a stabilization of the computational cost. Although the underlying physics is different, both approaches rely on the same fundamental principle: when trajectories undergo many interactions before termination, it becomes advantageous to exploit the full sequence of intermediate events rather than concentrating the estimator on a single final outcome. The present work shows that this principle can be carried over to diffusion problems with partially absorbing boundaries, thereby suggesting a unifying perspective across different classes of stochastic transport models.

More generally, the construction of the estimator $W_2$ reflects a different use of the information carried by the stochastic paths. Standard estimators such as $W_1$ rely exclusively on the final exit event and retain only the associated boundary contribution. In contrast, when $p_{\max}$ is small, each Brownian path typically explores the domain extensively before exiting, visiting the boundary many times and accumulating a large amount of intermediate information. The estimator $W_2$ is designed precisely to exploit this regime by incorporating contributions from all successive boundary interactions along the path. By distributing the weight of the estimator over the entire history of the path rather than concentrating it on a single terminal event, $W_2$ makes a more efficient use of the sampled paths. This perspective underlies the improved variance properties observed in the small-$p_{\max}$ limit and suggests a general strategy for constructing more effective Monte Carlo estimators in highly recurrent regimes.



\bibliographystyle{apsrev4-2}
\bibliography{biblio.bib}

@book{meyn2012markov,
  title={Markov chains and stochastic stability},
  author={Meyn, Sean P and Tweedie, Richard L},
  year={2012},
  publisher={Springer Science \& Business Media}
}

@article{Schoetter_2026, title={Coupling the atmospheric model Meso-NH-v5. 5 with the Monte-Carlo solver of conductive-radiative-convective heat exchanges stardis-v0. 11.1 to calculate the surface energy balance of complex geometries}, author={Schoetter, Robert and Caliot, Cyril and Retailleau, Florent and Nagel, Tim and Coustet, Christophe and Eymet, Vincent and Forest, Vincent and Hourdin, Fr{\'e}d{\'e}ric and Inagaki, Atsushi and Kotthaus, Simone and others}, journal={EGUsphere}, volume={2026}, pages={1--48}, year={2026}, doi={https://doi.org/10.5194/egusphere-2026-2061},
url={https://egusphere.copernicus.org/preprints/2026/egusphere-2026-2061/egusphere-2026-2061.pdf} }

@article{Penazzi_2024,
title = {Path integrals formulations leading to propagator evaluation for coupled linear physics in large geometric models},
journal = {Computer Physics Communications},
volume = {294},
pages = {108911},
year = {2024},
issn = {0010-4655},
doi = {https://doi.org/10.1016/j.cpc.2023.108911},
url = {https://www.sciencedirect.com/science/article/pii/S0010465523002564},
author = {L. Penazzi and S. Blanco and C. Caliot and C. Coustet and M. {El Hafi} and R. Fournier and J. Gautrais and A. Golijanek-Jȩdrzejczyk and M. Sans}
}

@misc{Lachieze-Rey-Markov-Chains,
  author       = {R. Lachi{\`e}ze-Rey},
  title        = {Cha{\^\i}nes de Markov (Condition de Doeblin and exponential convergence)},
  howpublished = {Lecture notes, Universit{\'e} Paris Descartes},
  year         = {2021},
  note         = {Available online; includes an explicit statement of Doeblin’s condition and its consequences}
}

@article{villefranque2023functionalized,
  title={A functionalized monte carlo 3D radiative transfer model: radiative effects of clouds over reflecting surfaces},
  author={Villefranque, Najda and Barker, Howard W and Cole, Jason NS and Qu, Zhipeng},
  journal={Journal of Advances in Modeling Earth Systems},
  volume={15},
  number={7},
  pages={e2023MS003674},
  year={2023},
  doi = {https://doi.org/10.1029/2023MS003674},
url = {https://agupubs.onlinelibrary.wiley.com/doi/abs/10.1029/2023MS003674},
  publisher={Wiley Online Library}
}

@article{villefranque2019path,
  title={A path-tracing Monte Carlo library for 3-d radiative transfer in highly resolved cloudy atmospheres},
  author={Villefranque, Najda and Fournier, Richard and Couvreux, Fleur and Blanco, St{\'e}phane and Cornet, C{\'e}line and Eymet, Vincent and Forest, Vincent and Tregan, Jean-Marc},
  journal={Journal of Advances in Modeling Earth Systems},
  volume={11},
  number={8},
  pages={2449--2473},
  year={2019},
  doi = {https://doi.org/10.1029/2018MS001602},
url = {https://agupubs.onlinelibrary.wiley.com/doi/abs/10.1029/2018MS001602},
  publisher={Wiley Online Library}
}

@article{dauchet2018addressing,
  title={Addressing nonlinearities in Monte Carlo},
  author={Dauchet, J{\'e}r{\'e}mi and Bezian, Jean-Jacques and Blanco, St{\'e}phane and Caliot, Cyril and Charon, Julien and Coustet, Christophe and El Hafi, Mouna and Eymet, Vincent and Farges, Olivier and Forest, Vincent and others},
  journal={Scientific reports},
  volume={8},
  number={1},
  pages={13302},
  year={2018},
  url = {https://doi.org/10.1038/s41598-018-31574-4},
  doi = {10.1038/s41598-018-31574-4},
  publisher={Nature Publishing Group UK London}
}

@article{terree2022addressing,
  title={Addressing the gas kinetics Boltzmann equation with branching-path statistics},
  author={Terr{\'e}e, Guillaume and El Hafi, Mouna and Blanco, St{\'e}phane and Fournier, Richard and Dauchet, J{\'e}r{\'e}mi and Gautrais, Jacques},
  journal={Physical Review E},
  volume = {105},
  issue = {2},
  pages = {025305},
  numpages = {20},
  year = {2022},
  month = {Feb},
  publisher = {American Physical Society},
  doi = {10.1103/PhysRevE.105.025305},
  url = {https://link.aps.org/doi/10.1103/PhysRevE.105.025305}
}

@article{nyffenegger2023monte,
  title={A Monte Carlo-Based Strategy to Assess Complex Kinetics: Application of the Null-Reaction Method to DAEM},
  author={Nyffenegger-Pere, Yaniss and Carrier, Marion and Eibner, Simon and El Hafi, Mouna and Nasfi, Manel and Sahim, Abderrahim},
  journal={The Journal of Physical Chemistry A},
  volume={127},
  number={8},
  pages={1988--1997},
  year={2023},
  doi = {10.1021/acs.jpca.2c06893},
  URL = {https://doi.org/10.1021/acs.jpca.2c06893},
  publisher={ACS Publications}
}

@article{dauchet2023wave,
  title={Wave-Scattering processes: path-integrals designed for the numerical handling of complex geometries},
  author={Dauchet, J{\'e}r{\'e}mi and Charon, Julien and Blanco, St{\'e}phane and Brunel, Laurent and Cornet, Jean-Fran{\c{c}}ois and Coustet, Christophe and El Hafi, Mouna and Eymet, Vincent and Forest, Vincent and Fournier, Richard and others},
  journal={Optics Letters},
  volume={48},
  number={18},
  pages={4909--4912},
  year={2023},
  publisher={Optica Publishing Group}
}

@inproceedings{tregan2019transient,
  title={Transient Conducto-Radiative Heat Transfer in a Single Monte Carlo Algorithm: Handling the Nonlinearity},
  author={Tregan, Jean-Marc and Blanco, St{\'e}phane and Caliot, C and Dauchet, J and El Hafi, M and Eymet, V and Fournier, Richard and Farges, O and Gautrais, J and Roger, M},
  booktitle={9th International Symposium on Radiative Transfer, RAD-19},
  year={2019}
}

@article{nyffenegger2024spectrally,
  title={Spectrally refined unbiased Monte Carlo estimate of the Earth’s global radiative cooling},
  author={Nyffenegger-P{\'e}r{\'e}, Yaniss and Armante, Raymond and Bati, M{\'e}gane and Blanco, St{\'e}phane and Dufresne, Jean-Louis and Hafi, Mouna El and Eymet, Vincent and Forest, Vincent and Fournier, Richard and Gautrais, Jacques and others},
  journal={Proceedings of the National Academy of Sciences},
  volume={121},
  number={5},
  pages={e2315492121},
  year={2024},
  doi = {10.1073/pnas.2315492121},
URL = {https://www.pnas.org/doi/abs/10.1073/pnas.2315492121},
  publisher={National Acad Sciences}
}

@article{sans2022solving,
  title={Solving transient coupled conductive and radiative transfers in porous media with a Monte Carlo Method: Characterization of thermal conductivity of foams using a numerical Flash Method},
  author={Sans, Morgan and Farges, Olivier and Schick, Vincent and Parent, Gilles},
  journal={International Journal of Thermal Sciences},
  volume={179},
  pages={107656},
  year={2022},
  doi = {https://doi.org/10.1016/j.ijthermalsci.2022.107656},
url = {https://www.sciencedirect.com/science/article/pii/S1290072922001934},
  publisher={Elsevier}
}

@inproceedings{ibarrart2018combined,
  title={Combined conductive-convective-radiative heat transfer in complex geometry using the Monte Carlo method: Application to solar receivers},
  author={Ibarrart, Loris and Caliot, Cyril and El Hafi, Mouna and Fournier, R and Blanco, St{\'e}phane and Dutour, S{\'e}bastien and Dauchet, Jeremi and Tregan, J-M and Eymet, Vincent and Forest, Vincent},
  booktitle={International Heat Transfer Conference Digital Library},
  year={2018},
  url={https://api.semanticscholar.org/CorpusID:126836871},
  organization={Begel House Inc.}
}

@article{penazzi2024path,
  title={Path integrals formulations leading to propagator evaluation for coupled linear physics in large geometric models},
  author={Penazzi, L{\'e}a and Blanco, St{\'e}phane and Caliot, Cyril and Coustet, Christophe and El Hafi, Mouna and Fournier, Richard and Gautrais, Jacques and Golijanek-Jȩdrzejczyk, Anna and Sans, M},
  journal={Computer Physics Communications},
  volume={294},
  pages={108911},
  year={2024},
  doi = {https://doi.org/10.1016/j.cpc.2023.108911},
  url = {https://www.sciencedirect.com/science/article/pii/S0010465523002564},
  publisher={Elsevier}
}

@article{tregan2023coupling,
  title={Coupling radiative, conductive and convective heat-transfers in a single Monte Carlo algorithm: A general theoretical framework for linear situations},
  author={Tregan, Jean Marc and Amestoy, Jean Luc and Bati, M{\'e}gane and B{\'e}zian, Jean-Jacques and Blanco, St{\'e}phane and Brunel, Laurent and Caliot, Cyril and Charon, Julien and Cornet, Jean-Francois and Coustet, Christophe and others},
  journal={PLoS One},
  volume={18},
  number={4},
  pages={e0283681},
  year={2023},
  publisher={Public Library of Science San Francisco, CA USA}
}

@article{villefranque2022teapot,
  title={The “teapot in a city”: A paradigm shift in urban climate modeling},
  author={Villefranque, Najda and Hourdin, Fr{\'e}d{\'e}ric and d’Alen{\c{c}}on, Louis and Blanco, St{\'e}phane and Boucher, Olivier and Caliot, Cyril and Coustet, Christophe and Dauchet, J{\'e}r{\'e}mi and El Hafi, Mouna and Eymet, Vincent and others},
  journal={Science Advances},
  volume={8},
  number={27},
  pages={eabp8934},
  doi = {10.1126/sciadv.abp8934},
  URL = {https://www.science.org/doi/abs/10.1126/sciadv.abp8934},
  year={2022},
  publisher={American Association for the Advancement of Science}
}

@article{caliot2024coupled,
  title={Coupled heat transfers resolution by Monte Carlo in urban geometry including direct and diffuse solar irradiations},
  author={Caliot, Cyril and d'Alen{\c{c}}on, Louis and Blanco, St{\'e}phane and Forest, Vincent and Fournier, Richard and Hourdin, Fr{\'e}d{\'e}ric and Retailleau, Florent and Schoetter, Robert and Villefranque, Najda},
  journal={International Journal of Heat and Mass Transfer},
  volume={222},
  pages={125139},
  doi = {https://doi.org/10.1016/j.ijheatmasstransfer.2023.125139},
url = {https://www.sciencedirect.com/science/article/pii/S001793102301284X},
  year={2024},
  publisher={Elsevier}
}

@article{bati2023coupling,
  title={Coupling Conduction, Convection and Radiative Transfer in a Single Path-Space: Application to Infrared Rendering},
  author={Bati, M{\'e}gane and Blanco, St{\'e}phane and Coustet, Christophe and Eymet, Vincent and Forest, Vincent and Fournier, Richard and Gautrais, Jacques and Mellado, Nicolas and Paulin, Mathias and Piaud, Benjamin},
  journal={ACM Transactions on Graphics (TOG)},
  volume={42},
  number={4},
  pages={1--20},
  url = {https://doi.org/10.1145/3592121},
  doi = {10.1145/3592121},
  year={2023},
  publisher={ACM New York, NY, USA}
}

@article{sawhney2023walk,
author = {Sawhney, Rohan and Miller, Bailey and Gkioulekas, Ioannis and Crane, Keenan},
title = {Walk on Stars: A Grid-Free Monte Carlo Method for PDEs with Neumann Boundary Conditions},
year = {2023},
issue_date = {August 2023},
publisher = {Association for Computing Machinery},
address = {New York, NY, USA},
volume = {42},
number = {4},
issn = {0730-0301},
url = {https://doi.org/10.1145/3592398},
doi = {10.1145/3592398},
journal={ACM Transactions on Graphics (TOG)},
month = {jul},
articleno = {80},
numpages = {20}
}

@article{miller2024walkin,
  title={Walkin’Robin: Walk on Stars with Robin Boundary Conditions},
  author={Miller, Bailey and Sawhney, Rohan and Crane, Keenan and Gkioulekas, Ioannis},
  journal={ACM Transactions on Graphics (TOG)},
  volume={43},
  number={4},
  pages={1--18},
  year={2024},
 	url = {https://doi.org/10.1145/3658153},
	doi = {10.1145/3658153},
  publisher={ACM New York, NY, USA}
}

@article{lions1984,
  author       = {Lions, Pierre-Louis and Sznitman, Alain-Sol},
  title        = {Stochastic Differential Equations with Reflecting Boundary Conditions},
  journal      = {Communications on Pure and Applied Mathematics},
  volume       = {37},
  number       = {4},
  pages        = {511--537},
  year         = {1984},
  doi          = {10.1002/cpa.3160370408}
}

@article{papanicolaou_1990,
  author       = {Papanicolaou, V. G.},
  title        = {The probabilistic solution of the third boundary value problem for second order elliptic equations},
  journal      = {Probability Theory and Related Fields},
  volume       = {87},
  pages        = {27--77},
  year         = {1990},
  doi          = {10.1007/BF01202891}
}

@ARTICLE{Einstein_1905,
       author = {Einstein, A.},
        title = {{\"U}ber die von der molekularkinetischen Theorie der W{\"a}rme geforderte Bewegung von in ruhenden Fl{\"u}ssigkeiten suspendierten Teilchen},
      journal = {Annalen der Physik},
         year = 1905,
        month = jan,
       volume = {322},
       number = {8},
        pages = {549-560},
          doi = {10.1002/andp.19053220806},
       adsurl = {https://ui.adsabs.harvard.edu/abs/1905AnP...322..549E}
}

@article{Budaev_2005,
  title={A probabilistic approach to wave propagation and scattering},
  author={Budaev, B. V. and Bogy, D. B.},
  journal={Radio science},
  volume={40},
  number={06},
  pages={1--11},
  year={2005},
  publisher={AGU}
}

@INPROCEEDINGS{Kac_1951,
       author = {Kac, M.},
        title = {On Some Connections between Probability Theory and Differential and Integral Equations},
    booktitle = {Second Berkeley Symposium on Mathematical Statistics and Probability},
         year = 1951,
       editor = {Neyman, J.},
        month = jan,
        pages = {189-215},
       adsurl = {https://ui.adsabs.harvard.edu/abs/1951bsms.conf..189K}
}

@INPROCEEDINGS{Kakutani_1944,
       author = {Kakutani, S.},
        title = {Two Dimensional Brownian Motion and Harmonic Function},
    booktitle = {Proceedings of Imperial Academy (Tokyo)},
         year = 1944,
	   volume = 20,
        pages = {706-714},
       adsurl = {https://doi.org/10.3792/pia/1195572706}
}

@article{Muller_1956,
author = {Muller, M. E.},
title = {{Some Continuous Monte Carlo Methods for the Dirichlet Problem}},
volume = {27},
journal = {The Annals of Mathematical Statistics},
number = {3},
publisher = {Institute of Mathematical Statistics},
pages = {569 -- 589},
year = {1956},
doi = {10.1214/aoms/1177728169},
URL = {https://doi.org/10.1214/aoms/1177728169}
}

@article{Feynman_1948,
  title = {Space-Time Approach to Non-Relativistic Quantum Mechanics},
  author = {Feynman, R. P.},
  journal = {Rev. Mod. Phys.},
  volume = {20},
  issue = {2},
  pages = {367--387},
  numpages = {0},
  year = {1948},
  month = {Apr},
  publisher = {American Physical Society},
  doi = {10.1103/RevModPhys.20.367},
  url = {https://link.aps.org/doi/10.1103/RevModPhys.20.367}
}

@article{Kac_1974,
 ISSN = {00357596, 19453795},
 URL = {http://www.jstor.org/stable/44236399},
 author = {Kac, M.},
 journal = {The Rocky Mountain Journal of Mathematics},
 number = {3},
 pages = {497--509},
 publisher = {Rocky Mountain Mathematics Consortium},
 title = {A STOCHASTIC MODEL RELATED TO THE TELEGRAPHER'S EQUATION},
 urldate = {2024-10-09},
 volume = {4},
 year = {1974}
}

@article{Maire_2006,
  TITLE = {{On a Monte Carlo method for neutron transport criticality computations}},
  AUTHOR = {Maire, S. and Talay, D.},
  URL = {https://amu.hal.science/hal-01479840},
  JOURNAL = {{IMA Journal of Numerical Analysis}},
  PUBLISHER = {{Oxford University Press (OUP)}},
  VOLUME = {26},
  NUMBER = {4},
  PAGES = {657-685},
  YEAR = {2006},
  MONTH = Oct,
  HAL_ID = {hal-01479840},
  HAL_VERSION = {v1},
}

@article{Ibarrart_2025,
    doi = {10.1371/journal.pone.0330604},
    author = {Ibarrart, Loris AND Blanco, Stéphane AND Caliot, Cyril AND Dauchet, Jérémi AND Eibner, Simon AND El Hafi, Mouna AND Farges, Olivier AND Forest, Vincent AND Fournier, Richard AND Gautrais, Jacques AND Konduru, Raj AND Penazzi, Léa AND Trégan, Jean-Marc AND Vourc’h, Thomas AND Yaacoub, Daniel},
    journal = {PLOS ONE},
    publisher = {Public Library of Science},
    title = {Advection, diffusion and linear transport in a single path-sampling Monte-Carlo algorithm: Getting insensitive to geometrical refinement},
    year = {2025},
    month = {09},
    volume = {20},
    url = {https://doi.org/10.1371/journal.pone.0330604},
    pages = {1-33},
    number = {9},

}

@article{Lejay_2010,
  TITLE = {{Simulating diffusions with piecewise constant coefficients using a kinetic approximation}},
  AUTHOR = {Lejay, A. and Maire, S.},
  URL = {https://inria.hal.science/inria-00358003},
  JOURNAL = {{Computer Methods in Applied Mechanics and Engineering}},
  PUBLISHER = {{Elsevier}},
  VOLUME = {199},
  NUMBER = {29-32},
  PAGES = {2014-2023},
  YEAR = {2010},
  MONTH = Jun,
  DOI = {10.1016/j.cma.2010.03.002},
  HAL_ID = {inria-00358003},
  HAL_VERSION = {v4},
}

@article{Hsu_1985,
author = {Hsu, P.},
title = {Probabilistic approach to the neumann problem},
journal = {Communications on Pure and Applied Mathematics},
volume = {38},
number = {4},
pages = {445-472},
doi = {https://doi.org/10.1002/cpa.3160380406},
url = {https://onlinelibrary.wiley.com/doi/abs/10.1002/cpa.3160380406},
eprint = {https://onlinelibrary.wiley.com/doi/pdf/10.1002/cpa.3160380406},
year = {1985}
}

@article{Brosamler_1976,
 ISSN = {00255521, 19031807},
 URL = {http://www.jstor.org/stable/24490771},
 author = {Brosamler, G.A},
 journal = {Mathematica Scandinavica},
 number = {1},
 pages = {137--147},
 publisher = {Mathematica Scandinavica},
 title = {A PROBABILISTIC SOLUTION OF THE NEUMANN PROBLEM},
 urldate = {2024-10-09},
 volume = {38},
 year = {1976}
}

@article{Bencherif_2009,
author = {Benchérif-Madani, A. and Pardoux, E.},
title = {A Probabilistic Formula for a Poisson Equation with Neumann Boundary Condition},
journal = {Stochastic Analysis and Applications},
volume = {27},
number = {4},
pages = {739--746},
year = {2009},
publisher = {Taylor \& Francis},
doi = {10.1080/07362990902976520},
URL = {   
        https://doi.org/10.1080/07362990902976520
},
eprint = { 
    
        https://doi.org/10.1080/07362990902976520
}

}

@article{Grebenkov_2019,
  title = {Probability distribution of the boundary local time of reflected Brownian motion in Euclidean domains},
  author = {Grebenkov, D.S.},
  journal = {Phys. Rev. E},
  volume = {100},
  issue = {6},
  pages = {062110},
  numpages = {14},
  year = {2019},
  month = {Dec},
  publisher = {American Physical Society},
  doi = {10.1103/PhysRevE.100.062110},
  url = {https://link.aps.org/doi/10.1103/PhysRevE.100.062110}
}

@article{Zhou_2017,
title = "Computation of the local time of reflecting brownian motion and the probabilistic representation of the neumann problem",
author = "Zhou, Y. and Cai, W. and Hsu, E.",
note = "Publisher Copyright: {\textcopyright} 2017, International Press.",
year = "2017",
doi = "10.4310/CMS.2017.v15.n1.a11",
volume = "15",
pages = "237--259",
journal = "Communications in Mathematical Sciences",
issn = "1539-6746",
publisher = "International Press of Boston, Inc.",
number = "1",
}

@article{Zhou_2016,
author = {Zhou, Y. and Cai, W.},
title = {Numerical Solution of the Robin Problem of Laplace Equations with a Feynman---Kac Formula and Reflecting Brownian Motions},
year = {2016},
issue_date = {October   2016},
publisher = {Plenum Press},
address = {USA},
volume = {69},
number = {1},
issn = {0885-7474},
url = {https://doi.org/10.1007/s10915-016-0184-y},
doi = {10.1007/s10915-016-0184-y},
journal = {J. Sci. Comput.},
month = oct,
pages = {107–121},
numpages = {15}
}

@article{Tessendorf_1987,
  title = {Radiative transfer as a sum over paths},
  author = {Tessendorf, J.},
  journal = {Phys. Rev. A},
  volume = {35},
  issue = {2},
  pages = {872--878},
  numpages = {0},
  year = {1987},
  month = {Jan},
  publisher = {American Physical Society},
  doi = {10.1103/PhysRevA.35.872},
  url = {https://link.aps.org/doi/10.1103/PhysRevA.35.872}
}

@article{Skorokhod_1961,
author = {Skorokhod, A.V.},
title = {Stochastic Equations for Diffusion Processes in a Bounded Region},
journal = {Theory of Probability \& Its Applications},
volume = {6},
number = {3},
pages = {264-274},
year = {1961},
doi = {10.1137/1106035},

URL = { 
    
        https://doi.org/10.1137/1106035
    
    

},
eprint = { 
    
        https://doi.org/10.1137/1106035
    
    

}
}

@book{Levy_1965,
title = "Processus Stochastiques et Mouvement Brownien",
author = "Lévy, P.",
year = "1965",
publisher = "Gauthier-Villars, Paris"}

@article{Smoluchowski_1906,
  title = {Essai d’une théorie du mouvement brownien et de milieux troubles},
  author = {Smoluchowski, M.},
  journal = {Bull. Acad. Sci. Cracovie},
  pages = {577–602},
  year = {1906}
}

@article{Bachelier_1901,
     author = {Bachelier, L.},
     title = {Th\'eorie math\'ematique du jeu},
     journal = {Annales scientifiques de l'\'Ecole Normale Sup\'erieure},
     pages = {143--209},
     publisher = {Elsevier},
     volume = {3e s{\'e}rie, 18},
     year = {1901},
     doi = {10.24033/asens.493},
     url = {http://www.numdam.org/articles/10.24033/asens.493/}
}

@article{Onsager_1953,
  title = {Fluctuations and Irreversible Processes},
  author = {Onsager, L. and Machlup, S.},
  journal = {Phys. Rev.},
  volume = {91},
  issue = {6},
  pages = {1505--1512},
  numpages = {0},
  year = {1953},
  month = {Sep},
  publisher = {American Physical Society},
  doi = {10.1103/PhysRev.91.1505},
  url = {https://link.aps.org/doi/10.1103/PhysRev.91.1505}
}

@article{Wiener_1921,
 ISSN = {00278424, 10916490},
 URL = {http://www.jstor.org/stable/84448},
 author = {Wiener, N.},
 journal = {Proceedings of the National Academy of Sciences of the United States of America},
 number = {9},
 pages = {253--260},
 publisher = {National Academy of Sciences},
 title = {The Average of an Analytic Functional},
 urldate = {2024-10-24},
 volume = {7},
 year = {1921}
}

@article{Dauchet_2023,
author = {J\'{e}r\'{e}mi Dauchet and Julien Charon and St\'{e}phane Blanco and Laurent Brunel and Jean-Fran\c{c}ois Cornet and Christophe Coustet and Mouna El Hafi and Vincent Eymet and Vincent Forest and Richard Fournier and Fabrice Gros and Benjamin Piaud and Guillaume Terr\'{e}e and Thomas Vourc'h},
journal = {Optics Letters},
number = {18},
pages = {4909--4912},
publisher = {Optica Publishing Group},
title = {Wave-scattering processes: path-integrals designed for the numerical handling of complex geometries},
volume = {48},
month = {Sep},
year = {2023},
url = {https://opg.optica.org/ol/abstract.cfm?URI=ol-48-18-4909},
doi = {10.1364/OL.500487}
}

@article{Lewy_1928,
author = {Lewy, H. and Friedrichs, K. and Courant, R.},
journal = {Mathematische Annalen},
pages = {32-74},
title = {Über die partiellen Differenzengleichungen der mathematischen Physik},
url = {http://eudml.org/doc/159283},
volume = {100},
year = {1928},
}

@article{Haji_1966,
 ISSN = {00361399},
 URL = {http://www.jstor.org/stable/2946271},
 author = {Haji-Sheikh, A. and Sparrow, E.M.},
 journal = {SIAM Journal on Applied Mathematics},
 number = {2},
 pages = {370--389},
 publisher = {Society for Industrial and Applied Mathematics},
 title = {The Floating Random Walk and Its Application to Monte Carlo Solutions of Heat Equations},
 urldate = {2024-10-20},
 volume = {14},
 year = {1966}
}

@book{Ermakov_1989,
title = "Random Processes for Classical Equations of Mathematical Physics
",
author = "Ermakov, S.M. and Nekrutkin, V.V. and Sipin, A.N.",
year = "1989",
isbn = "978-0-7923-0036-6",
issn = "0169-6378 ",
doi ="https://doi.org/10.1007/978-94-009-2243-3",
publisher = "Springer Dordrecht",
}

@article{Sabelfeld_2017,
url = {https://doi.org/10.1515/mcma-2017-0113},
title = {Random walk on spheres algorithm for solving transient drift-diffusion-reaction problems},
author = {Sabelfeld, K. K.},
pages = {189--212},
volume = {23},
number = {3},
journal = {Monte Carlo Methods and Applications},
doi = {doi:10.1515/mcma-2017-0113},
year = {2017},
lastchecked = {2024-12-25}
}

@article{Sabelfeld_2016,
 title={Random walk on spheres method for solving drift-diffusion problems},
 author={Sabelfeld, K. K.},
 journal={Monte Carlo Methods and Applications},
 volume={22},
 number={4},
 pages={265--275},
 year={2016},
 doi = {doi:10.1515/mcma-2016-0118},
 publisher={De Gruyter}
}

@article{Elepov_1969, title={Solution of the dirichlet problem for the equation $\Delta$u-cu = -q by a model of “walks on spheres”}, author={Elepov, B. S. and Mikhailov, G. A.}, journal={Ussr Computational Mathematics and Mathematical Physics}, year={1969}, volume={9}, pages={194-204}, url={https://api.semanticscholar.org/CorpusID:121672675} }

@article{Ye_2025,
title = {Escape-from-a-layer approach for simulating the boundary local time in Euclidean domains},
journal = {Journal of Computational Physics},
volume = {537},
pages = {114099},
year = {2025},
issn = {0021-9991},
doi = {https://doi.org/10.1016/j.jcp.2025.114099},
url = {https://www.sciencedirect.com/science/article/pii/S0021999125003821},
author = {Yilin Ye and Adrien Chaigneau and Denis S. Grebenkov}
}

@article{Green_1828,
title = {An Essay on the Application of mathematical Analysis to the theories of Electricity and Magnetism},
author = {Green, G.},
year = {1828},
editor = {Harvard University},
journal = {Journ. f. Math}
}

@article{Ito_1944,
  title={stochastic integral},
  author={It{\^o}, K.},
  journal={Proceedings of the Imperial Academy},
  volume={20},
  number={8},
  pages={519--524},
  year={1944},
  publisher={The Japan Academy}
}

\appendix

\section{Feynman-Kac's formulations in Box 1.}\label{app:A}

\subsection{Ito's lemma for the reflected Brownian motion.}

Let us begin with a formal derivation of Itô's lemma for the reflected Brownian motion.
\begin{equation}
\text{d}\boldsymbol{\mathcal{X}}_t=\boldsymbol{\nabla}D(\boldsymbol{\mathcal{X}}_t)\text{d}t+\sqrt{2D(\boldsymbol{\mathcal{X}}_t)}\text{d}\boldsymbol{\mathfrak{W}}_t-\mathbf{n}(\boldsymbol{\mathcal{X}}_t)\text{d}L_t
\end{equation}
This lemma will be pivotal for deriving the multiplicative probabilistic representation of the observable $u(\mathbf{x})$ in the following section.
Indeed, let us consider the a function $u$.
Then Itô's lemma can be derived by considering
\begin{equation}
\begin{split}
\text{d}u(\boldsymbol{\mathcal{X}}_t)&=\boldsymbol{\nabla}u(\boldsymbol{\mathcal{X}}_t)^\dagger\text{d}\boldsymbol{\mathcal{X}}_t+\frac{1}{2}\text{d}\boldsymbol{\mathcal{X}}_t^\dagger\mathds{H}\text{ess}[u(\boldsymbol{\mathcal{X}}_t)]\text{d}\boldsymbol{\mathcal{X}}_t\\
&=\sum_i\partial_{X_t^i}u(\boldsymbol{\mathcal{X}}_t)\text{d}X_t^i+\sum_{i,j}\partial^2_{X_t^iX_t^j}u(\boldsymbol{\mathcal{X}}_t)\text{d}X_t^i\text{d}X_t^j
\end{split}\label{eq:app:ito}
\end{equation}
However,
\begin{equation}
\text{d}X_t^i\text{d}X_t^j=2D(\boldsymbol{\mathcal{X}}_t)\delta_{i,j}\text{d}t
\end{equation}
One can therefore write \eqref{eq:app:ito} as 
\begin{equation}
\begin{split}
\text{d}u(\boldsymbol{\mathcal{X}}_t)=&\sqrt{2D(\boldsymbol{\mathcal{X}}_t)}\boldsymbol{\nabla}u(\boldsymbol{\mathcal{X}}_t)\cdot\text{d}\boldsymbol{\mathfrak{W}}_t+\boldsymbol{\nabla}D(\boldsymbol{\mathcal{X}}_t)\cdot\boldsymbol{\nabla}u(\boldsymbol{\mathcal{X}}_t)\text{d}t\\
&-\boldsymbol{\nabla}u(\boldsymbol{\mathcal{X}}_t)\cdot\mathbf{n}(\boldsymbol{\mathcal{X}}_t)\text{d}L_t\\
&+D(\boldsymbol{\mathcal{X}}_t)\nabla^2u(\boldsymbol{\mathcal{X}}_t)\text{d}t
\end{split}
\end{equation}
\textit{i.e.}
\begin{equation}
\begin{split}
\text{d}u(\boldsymbol{\mathcal{X}}_t)=&\sqrt{2D(\boldsymbol{\mathcal{X}}_t)}\boldsymbol{\nabla}u(\boldsymbol{\mathcal{X}}_t)\cdot\text{d}\boldsymbol{\mathfrak{W}}_t+\boldsymbol{\nabla}(D(\boldsymbol{\mathcal{X}}_t)\boldsymbol{\nabla}u(\boldsymbol{\mathcal{X}}_t))\text{d}t\\
&-\boldsymbol{\nabla}u(\boldsymbol{\mathcal{X}}_t)\cdot\mathbf{n}(\boldsymbol{\mathcal{X}}_t)\text{d}L_t
\end{split}\label{eq:app:itoPRBM}
\end{equation}
since $\boldsymbol{\nabla}D\cdot\boldsymbol{\nabla}u+D\nabla^2u=\boldsymbol{\nabla}\cdot(D\boldsymbol{\nabla}u)$

\subsection{Multiplicative form.}

Let us now define the multiplicative functional $M_t$ as
\begin{equation}
M_t:=\text{exp}\left\{-\int_0^t\beta(\boldsymbol{\mathcal{X}}_s)\text{d}L_s\right\}
\end{equation}
Thereby
\begin{equation}
\text{d}M_t=-\beta(\boldsymbol{\mathcal{X}}_t)M_t\text{d}L_t~~~~~~;~~~~~~M_0=1
\end{equation}
Let us then consider $u$ solution to the stationary purely diffusive Robin problem \eqref{eq:diffusion}.
From the Robin boundary condition, $\boldsymbol{\nabla}u\cdot\mathbf{n}=-\beta(u-u_\text{ext})$, Itô's lemma for the reflected Brownian motion \eqref{eq:app:itoPRBM} reads now
\begin{equation}
\begin{split}
\text{d}u(\boldsymbol{\mathcal{X}}_t)=&\sqrt{2D(\boldsymbol{\mathcal{X}}_t)}\boldsymbol{\nabla}u(\boldsymbol{\mathcal{X}}_t)\cdot\text{d}\boldsymbol{\mathfrak{W}}_t-s(\boldsymbol{\mathcal{X}}_t)\text{d}t\\
&+\beta(\boldsymbol{\mathcal{X}}_t)(u(\boldsymbol{\mathcal{X}}_t)-u_\text{ext}(\boldsymbol{\mathcal{X}}_t))\text{d}L_t
\end{split}
\end{equation}
taking into account that $\boldsymbol{\nabla}\cdot(D\boldsymbol{\nabla}u)=-s$.
It follows that
\begin{equation}
\begin{split}
\text{d}(M_tu(\boldsymbol{\mathcal{X}}_t))&=M_t\text{d}u(\boldsymbol{\mathcal{X}}_t)+u(\boldsymbol{\mathcal{X}}_t)\text{d}M_t\\
&=\sqrt{2D(\boldsymbol{\mathcal{X}}_t)}M_t\boldsymbol{\nabla}u(\boldsymbol{\mathcal{X}}_t)\cdot\text{d}\boldsymbol{\mathfrak{W}}_t-M_ts(\boldsymbol{\mathcal{X}}_t)\text{d}t\\
&+\beta(\boldsymbol{\mathcal{X}}_t)M_t(u(\boldsymbol{\mathcal{X}}_t)-u_\text{ext}(\boldsymbol{\mathcal{X}}_t))\text{d}L_t\\
&-u(\boldsymbol{\mathcal{X}}_t)\beta(\boldsymbol{\mathcal{X}}_t)M_t\text{d}L_t
\end{split}\label{eq:app:dMt}
\end{equation}
Simplifying and integrating \eqref{eq:app:dMt} leads us to
\begin{equation}
\begin{split}
M_tu(\boldsymbol{\mathcal{X}}_t)&=u(\mathbf{x})+\int_0^t\sqrt{2D(\boldsymbol{\mathcal{X}}_s)}M_s\boldsymbol{\nabla}u(\boldsymbol{\mathcal{X}}_s)\cdot\text{d}\boldsymbol{\mathfrak{W}}_s\\
&-\int_0^tM_s s(\boldsymbol{\mathcal{X}}_s)\text{d}s+\int_0^tM_s\beta(\boldsymbol{\mathcal{X}}_s)u_\text{ext}(\boldsymbol{\mathcal{X}}_s)\text{d}L_s
\end{split}\label{eq:app:Mt}
\end{equation}
Then, as $\boldsymbol{\nabla}u(\boldsymbol{\mathcal{X}}_s)\cdot\text{d}\boldsymbol{\mathfrak{W}}_s$ is a martingale of zero mean, the expectation of \eqref{eq:app:Mt} provides us with
\begin{equation}
\begin{split}
u(\mathbf{x})=&\mathds{E}\left[M_tu(\boldsymbol{\mathcal{X}}_t)\right]\\
&+\mathds{E}\left[\int_0^tM_s s(\boldsymbol{\mathcal{X}}_s)\text{d}s+\int_0^tM_s\beta(\boldsymbol{\mathcal{X}}_s)u_\text{ext}(\boldsymbol{\mathcal{X}}_s)\text{d}L_s\right]
\end{split}
\end{equation}
Finally, as $t\to\infty$, and since $u$ is a bounded function, the multiplicative representation \eqref{eq:multiplicative} of $u$ yields :
\begin{equation}
u(\mathbf{x})=\mathds{E}\left[\int_0^tM_s s(\boldsymbol{\mathcal{X}}_s)\text{d}s+\int_0^tM_s\beta(\boldsymbol{\mathcal{X}}_s)u_\text{ext}(\boldsymbol{\mathcal{X}}_s)\text{d}L_s\right]
\end{equation}

\subsection{Stopping-time form.}

\paragraph{Stopping time and survival probability.}

Let us recall the stopping time \eqref{eq:stopping_time} 
\begin{equation}
\mathcal{T}_s:=\text{inf}\left\{t\geq 0~:~\int_0^t\beta(\boldsymbol{\mathcal{X}}_{s})\text{d}L_{s}>\mathcal{E}\right\}
\end{equation}
given $\mathcal{E}\sim\text{Exp}(1)$.
The stochastic process $\{\boldsymbol{\mathcal{X}}_s\}_s$ is thus killed the first time the accumulator $\int_0^t\beta(\boldsymbol{\mathcal{X}}_{s})\text{d}L_{s}$ is greater than a given realization of $\mathcal{E}$, knowing $\gamma$ (itself a realization of the path $\Gamma$).  
Therefore,
\begin{equation}
\mathcal{T}_s\leq t\Leftrightarrow\exists~s\leq t,~\int_0^s\beta(\boldsymbol{\mathcal{X}}_{s'})\text{d}L_{s'}>\mathcal{E}
\end{equation}
It implies that
\begin{equation}
\mathcal{T}_s>t\Leftrightarrow\forall s\leq t~\int_0^s\beta(\boldsymbol{\mathcal{X}}_{s'})\text{d}L_{s'}<\mathcal{E}
\end{equation}
and, in particular, for $s=t$
\begin{equation}
\int_0^t\beta(\boldsymbol{\mathcal{X}}_{s})\text{d}L_{s}<\mathcal{E}
\end{equation} 
Hence, the survival probability can be expressed as
\begin{equation}
\begin{split}
\mathds{S}(t|\Gamma)&=\mathds{P}\left\{\mathcal{T}_s\geq t|\Gamma\right\}\\
&=\mathds{P}\left\{\mathcal{E}>\int_0^t\beta(\boldsymbol{\mathcal{X}}_s)\text{d}L_s\right\}\\
&=\int_{\int_0^t\beta(\boldsymbol{\mathcal{X}}_s)\text{d}L_s}^{+\infty}\text{e}^{-s}\text{d}s\\
&=\text{exp}\left\{-\int_0^t\beta(\boldsymbol{\mathcal{X}}_{s})\text{d}L_{s}\right\}\\
&=M_t
\end{split}\label{eq:app:survival}
\end{equation}
Finally, the killing probability $\mathds{K}(t|\Gamma)$ can be expressed as
\begin{equation}
\mathds{K}(t|\Gamma)=1-\mathds{S}(t|\Gamma)
\end{equation}
such that
\begin{equation}
\text{d}\mathds{K}(t|\Gamma)=M_t\beta(\boldsymbol{\mathcal{X}}_t)\text{d}L_t
\end{equation}

\paragraph{Functional relation.}

This paragraph is dedicated to the formal proof of the functional relation exposed in the the Box 1, which is pivotal to proove the equivalence between the stopping time form of the observable $u(\mathbf{x})$ and its multiplicative form.
With this aim, one can use the expression \eqref{eq:app:survival} of the survival probability and the law of total expectation to show that
\begin{equation}
\begin{split}
\mathds{E}\left[\int_0^{\mathcal{T}_s}F(\boldsymbol{\mathcal{X}}_t)\text{d}t\right]&=\mathds{E}\left[\int_0^{+\infty}\mathds{1}_{\{t\leq \mathcal{T}_s\}}F(\boldsymbol{\mathcal{X}}_t)\text{d}t\right]\\
&\hspace{-0.5cm}=\mathds{E}\left[\int_0^{+\infty}\mathds{E}\left[\mathds{1}_{\{t\leq \mathcal{T}_s\}}|\Gamma\right]F(\boldsymbol{\mathcal{X}}_t)\text{d}t\right]\\
&\hspace{-0.5cm}=\mathds{E}\left[\int_0^{+\infty}\mathds{P}\left\{t\leq \mathcal{T}_s\right\}F(\boldsymbol{\mathcal{X}}_t)\text{d}t\right]\\
&\hspace{-0.5cm}=\mathds{E}\left[\int_0^{+\infty}\mathds{P}\left\{\mathcal{E}>\int_0^t\beta(\boldsymbol{\mathcal{X}}_{s})\text{d}L_{s}\right\}F(\boldsymbol{\mathcal{X}}_t)\text{d}t\right]\\
&\hspace{-0.5cm}=\mathds{E}\left[\int_0^{+\infty}M_tF(\boldsymbol{\mathcal{X}}_t)\text{d}t\right]
\end{split}\label{eq:app:functional_relation}
\end{equation}
which corresponds exactly to equation \eqref{eq:functional_relation}.

\paragraph{Equivalence of the stopping time form.}

In this section, we aim at showing the exact equivalence between the multiplicative form \eqref{eq:multiplicative} and the stopping-time form \eqref{eq:killed} of $u(\mathbf{x})$.
First of all, the functional relation \eqref{eq:app:functional_relation} leaves us with
\begin{equation}
\mathds{E}\left[\int_0^{+\infty}M_ts(\boldsymbol{\mathcal{X}}_t)\text{d}t\right]=\mathds{E}\left[\int_0^{\mathcal{T}_s}s(\boldsymbol{\mathcal{X}=}_t)\text{d}t\right]\label{eq:app:A21}
\end{equation}
Then, by the law of total expectation, one can express 
\begin{equation}
\begin{split}
\mathds{E}\left[u_\text{ext}(\boldsymbol{\mathcal{X}}_{\mathcal{T}_s})\right]&=\mathds{E}\left[\mathds{E}\left[u_\text{ext}(\boldsymbol{\mathcal{X}}_{\mathcal{T}_s})\Big|\Gamma\right]\right]\\
&=\mathds{E}\left[\int_0^{+\infty}u_\text{ext}(\boldsymbol{\mathcal{X}}_t)\text{d}\mathds{K}(t|\Gamma)\right]\\
&=\mathds{E}\left[\int_0^{+\infty}u_\text{ext}(\boldsymbol{\mathcal{X}}_t)M_t\beta(\boldsymbol{\mathcal{X}}_t)\text{d}L_t\right]
\end{split}\label{eq:app:A22}
\end{equation}
All together, \eqref{eq:app:A21} and \eqref{eq:app:A22} provide us with the equivalent probabilistic representation of $u(\mathbf{x})$ :
\begin{equation}
u(\mathbf{x})=\mathds{E}\left[u_\text{ext}(\boldsymbol{\mathcal{X}}_{\mathcal{T}_s})+\int_0^{\mathcal{T}_s}s(\boldsymbol{\mathcal{X}}_t)\text{d}t\right]
\end{equation}
in terms of stopping time and killed stochastic process at the boundary.

\section{Model for the variance}

In this section, we use Itô stochastic calculus to exhibit the governing equation of $\mathds{V}(\mathbf{x})\equiv\mathds{V}[\mathcal{F}_{\mathcal{T}_{\partial\Omega}}|\mathbf{x}]$ given the Feynman-Kac representation $\mathds{E}[\mathcal{F}_{\mathcal{T}_{\partial\Omega}}|\mathbf{x}]$ of $u(\mathbf{x})$, solution to a purely diffusive stationnary Dirichlet problem with volumic sources $s(\mathbf{x})$.
We show that $\mathds{V}[\mathcal{F}_{\mathcal{T}_{\partial\Omega}}|\mathbf{x}]$ undergoes a purely diffusive problem with volumic sources $2D|\boldsymbol{\nabla}u(\mathbf{x})|^2$.
As $\mathds{V}[\mathcal{F}_{\mathcal{T}_{\partial\Omega}}|\mathbf{x}]=\mathds{E}[\mathcal{F}_{\mathcal{T}_{\partial\Omega}}^2|\mathbf{x}]-u^2(\mathbf{x})$, it is interesting to study the second moment $\mathds{E}[\mathcal{F}_{\mathcal{T}_{\partial\Omega}}^2|\mathbf{x}]$ of the stochastic functional $\mathcal{F}_t$ defined by
\begin{equation}
\mathcal{F}_t:=u(\boldsymbol{\mathcal{X}}_t)+\int_0^t\text{d}s~s(\boldsymbol{\mathcal{X}}_s)
\end{equation}
given $\boldsymbol{\mathcal{X}}_t=\mathbf{x}+\sqrt{2D}\text{d}\boldsymbol{\mathfrak{W}}_t$.
In this view, one can write the governing stochastic differential equation of the squared functional $\mathcal{F}_t^2$ given Itô's lemma :
\begin{equation}
\text{d}(\mathcal{F}_t^2)=2\mathcal{F}_t\text{d}\mathcal{F}_t+(\text{d}\mathcal{F}_t)^2
\end{equation}
However, using the Feynman-Kac's representation of $u(\mathbf{x})$ leads us to
\begin{equation}
\begin{split}
(\text{d}\mathcal{F}_t)^2&=\left(\text{d}u(\boldsymbol{\mathcal{X}}_t)+s(\boldsymbol{\mathcal{X}}_t)\text{d}t\right)^2\\
&=\left(D\nabla^2u(\boldsymbol{\mathcal{X}}_t)\text{d}t+\sqrt{2D}\boldsymbol{\nabla}u(\boldsymbol{\mathcal{X}}_t)\cdot\text{d}\boldsymbol{\mathfrak{W}}_t+s(\boldsymbol{\mathcal{X}}_t)\text{d}t\right)^2\\
&=2D|\boldsymbol{\nabla}u(\boldsymbol{\mathcal{X}}_t)|^2\text{d}t
\end{split}
\end{equation}
so that
\begin{equation}
\text{d}(\mathcal{F}_t^2)=2\mathcal{F}_t\text{d}\mathcal{F}_t+2D|\boldsymbol{\nabla}u(\boldsymbol{\mathcal{X}}_t)|^2\text{d}t\label{eq:app:dF2}
\end{equation}
Then, since $\mathcal{F}_0=u(\mathbf{x})$, the stochastic differential equation \eqref{eq:app:dF2} can be integrated so that
\begin{equation}
\mathcal{F}_{\mathcal{T}_{\partial\Omega}}^2=u^2(\mathbf{x})+2\int_0^{\mathcal{T}_{\partial\Omega}}\mathcal{F}_t\text{d}\mathcal{F}_t+\int_0^{\mathcal{T}_{\partial\Omega}} 2D|\boldsymbol{\nabla}u(\boldsymbol{\mathcal{X}}_t)|^2\text{d}t\label{eq:app:F2}
\end{equation}
We can now search for the expectation of \eqref{eq:app:F2}, having in mind that $\mathcal{F}_t\text{d}\mathcal{F}_t$ is a martingale of zero mean.
Hence,
\begin{equation}
\mathds{V}(\mathbf{x})=\mathds{E}\left[\int_0^{\mathcal{T}_{\partial\Omega}}2D|\boldsymbol{\nabla}u(\boldsymbol{\mathcal{X}}_t)|^2\text{d}t\right]
\end{equation}
However, this formal expression of $\mathds{V}(\mathbf{x})$ can itself be read as the Feynman-Kac's representation of a purely diffusive and stationary problem with volumic sources set by $2D|\boldsymbol{\nabla}u(\mathbf{x})|^2$ :
\begin{equation}
\boldsymbol{\nabla}\cdot(D\boldsymbol{\nabla}\mathds{V}(\mathbf{x}))=-2D|\boldsymbol{\nabla}u(\mathbf{x})|^2
\end{equation}


\section{Uniform bound on the relative variance of the estimators $W_2$}

We derive a unified bound for the estimators $W_{2,h}$ and $W_{2,s}$ in the general case where $D(\mathbf x)$ and $p(\mathbf y)$ vary spatially in the domain and on the boundary, respectively. We assume that $D$ is bounded :
\begin{equation}
0 < D_{\min} \le D(\mathbf x) \le D_{\max}.
\end{equation}

Both estimators can be written in the recursive form, for $\mathbf y \in \partial D_o$,
\begin{equation}
W_2(\mathbf y) = A(\mathbf y) + (1 - p(\mathbf y))\, W_2(\phi(\mathbf y)),
\end{equation}
where $\phi(\mathbf y) = \mathbf y - \delta \mathbf n(\mathbf y)$. The term $A(\mathbf y)$ is given by
\begin{equation}
A(\mathbf y) =
\begin{cases}
p(\mathbf y)\, u_{\mathrm{ext}}(\mathbf y), & \text{for } W_{2,h}, \\
M_s(\mathbf y), & \text{for } W_{2,s},
\end{cases}
\end{equation}
where
\begin{equation}
M_s(\mathbf y)=\int_0^{\tau_{\mathbf y}} s(X_t)\,dt,
\end{equation}
and $\tau_{\mathbf y}$ is the first return time to the boundary of the diffusion process started from $\phi(\mathbf y)$. Since the process is restarted at a fixed distance $\delta>0$ from the boundary, $\tau_{\mathbf y}$ admits uniformly bounded moments, and therefore so does $M_s(\mathbf y)$.

We define $u = \mathds{E}[W_2]$, $g = \mathds{E}[W_2^2]$, and $v = \mathds{V}(W_2)$. As shown in Appendix~B for the general operator with variable diffusion coefficient,
\begin{equation}
\boldsymbol{\nabla} \cdot \bigl(D(\mathbf x)\boldsymbol{\nabla} v(\mathbf x)\bigr) = - 2 D(\mathbf x)\, |\boldsymbol{\nabla} u(\mathbf x)|^2
\end{equation}

Taking expectations in the boundary recursion gives
\begin{equation}
u(\mathbf y) = \mathds{E}[A(\mathbf y)] + (1 - p(\mathbf y)) u(\phi(\mathbf y)),
\end{equation}
and a direct computation yields
\begin{equation}
v(\mathbf y) = \mathds{V}(A(\mathbf y)) + (1 - p(\mathbf y))^2 v(\phi(\mathbf y)).
\end{equation}
In particular,
\begin{equation}
\mathds{V}(A(\mathbf y)) =
\begin{cases}
0, & \text{for } W_{2,h}, \\
\mathds{V}(M_s(\mathbf y)) \le C, & \text{for } W_{2,s}.
\end{cases}
\end{equation}

Moreover, standard elliptic estimates imply
\begin{equation}
\|\boldsymbol{\nabla} u\|_{L^\infty(D)} \le C\, p_{\max},
\end{equation}
hence, using the boundedness of $D$,
\begin{equation}
\|\nabla \cdot (D\nabla v)\|_{L^\infty(D)} \le C\, p_{\max}^2.
\end{equation}

Using the Green--Poisson representation associated with the operator $\boldsymbol{\nabla}\cdot(D\boldsymbol{\nabla})$, the boundary relation for $v$ can be rewritten as a non-local integral equation of the form
\begin{equation}
v(\mathbf y) = b(\mathbf y) + K v(\mathbf y),
\end{equation}
where $K$ is an integral operator whose kernel is weighted by $(1-p(\mathbf y))^2$, and $b(\mathbf y)$ collects the contributions of the local variance term and the volumetric source $-2D|\boldsymbol{\nabla} u|^2$.

Using the normalization of the associated harmonic measure, one obtains the bound

\begin{equation}
\sup_{\mathbf y \in \partial D} \left| \int_{\partial D} K(\mathbf y,\boldsymbol{\xi})\,\psi(\boldsymbol{\xi})\,d\sigma(\boldsymbol{\xi}) \right|
\le (1-\lambda p_{\max})^2 \|\psi\|_\infty,
\end{equation}
Since $(1-\lambda p_{\max})^2 < 1$, the operator is contractive, and iterating the above relation yields
\begin{equation}
\|v\|_{L^\infty} \le \frac{\|b\|_{L^\infty}}{1-(1-\lambda p_{\max})^2}.
\end{equation}

Moreover,
\begin{equation}
\|b\|_{L^\infty} \le
\begin{cases}
C\, p_{\max}^2, & \text{for } W_{2,h}, \\
C, & \text{for } W_{2,s}.
\end{cases}
\end{equation}
Hence,
\begin{equation}
\|v\|_{L^\infty} \le
\begin{cases}
C\, p_{\max}, & \text{for } W_{2,h}, \\
\displaystyle \frac{C}{p_{\max}}, & \text{for } W_{2,s}.
\end{cases}
\end{equation}

Finally, using $\mathds{E}[W_{2,h}] \ge c$ and $\mathds{E}[W_{2,s}] \ge c/p_{\max}$, one obtains
\begin{equation}
\frac{\sqrt{\mathds{V}(W_2)}}{\mathds{E}[W_2]} \le C \sqrt{p_{\max}},
\end{equation}
which shows that the relative standard deviation vanishes as $\sqrt{p_{\max}}$.

\section{Lower bound on the relative standard deviation of $W_1$}

In this section, we show that, in contrast with the estimator $W_2$, the relative standard deviation of $W_1$ does not vanish in the limit $p_{\max} \to 0$.

We consider the homogeneous contribution $W_{1,h}$, defined by
\begin{equation}
W_{1,h} = u_{\mathrm{ext}}(\mathbf X),
\end{equation}
where $\mathbf X$ denotes the exit point of the path after a random number of boundary interactions.

When the exit probability $p$ becomes small, the particle undergoes a large number of reflections before exiting the domain. As a result, the exit point $\mathbf X$ becomes effectively decorrelated from its initial position and explores the boundary in a nearly uniform way.

In this regime, $W_{1,h}$ behaves as a random sampling of the boundary values $u_{\mathrm{ext}}$ according to a limiting distribution on $\partial D_o$. Therefore, its fluctuations remain of order one and do not vanish as $p_{\max} \to 0$.

More precisely, assuming that $u_{\mathrm{ext}}$ is not constant on the boundary, there exists a constant $c > 0$, independent of $p_{\max}$, such that
\begin{equation}
\liminf_{p_{\max} \to 0}
\frac{\sqrt{\mathrm{Var}(W_{1,h})}}{\mathds{E}(W_{1,h})}
\ge c.
\end{equation}

This shows that the relative standard deviation of $W_{1,h}$ remains bounded away from zero in the small-$p_{\max}$ regime.

The same conclusion holds for the full estimator $W_1 = W_{1,h} + W_{1,s}$, since the source contribution does not suppress the fluctuations induced by the random exit point.

This behavior is in sharp contrast with that of the estimator $W_2$, for which the multiplicative structure induces a progressive damping of the contributions, leading to a vanishing relative standard deviation as $p_{\max} \to 0$.

\end{document}